\documentclass{IEEEtaes}

\usepackage{array,amsthm}
\usepackage{graphicx}
\usepackage{amsmath,amssymb,amsfonts}
\usepackage{bm}
\usepackage{booktabs}
\usepackage{cite}
\usepackage[caption=false,font=footnotesize]{subfig}
\usepackage{pifont}
\usepackage{xcolor}
\makeatletter
\@ifpackageloaded{hyperref}{\hypersetup{colorlinks=true,allcolors=blue}}{\usepackage[colorlinks=true,allcolors=blue]{hyperref}}
\usepackage{soul}
\makeatother

\jvol{XX}
\jnum{XX}
\jmonth{XXXXX}
\paper{1234567}
\pubyear{2026}
\doiinfo{TAES.2026.Doi Number}

\graphicspath{{figs_v51/}{figs/}}

\DeclareMathOperator{\diag}{diag}
\DeclareMathOperator{\tr}{tr}
\DeclareMathOperator{\vect}{vec}
\newcommand{\C}{\mathbb{C}}
\newcommand{\E}{\mathbb{E}}
\newcommand{\bX}{\mathbf{X}}
\newcommand{\bY}{\mathbf{Y}}
\newcommand{\bD}{\mathbf{D}}
\newcommand{\bS}{\mathbf{S}}
\newcommand{\bF}{\mathbf{F}}
\newcommand{\bH}{\mathbf{H}}
\newcommand{\bI}{\mathbf{I}}
\newcommand{\bP}{\mathbf{P}}
\newcommand{\bA}{\mathbf{A}}
\newcommand{\bR}{\mathbf{R}}
\newcommand{\bW}{\mathbf{W}}
\newcommand{\bG}{\mathbf{G}}
\newcommand{\bx}{\mathbf{x}}
\newcommand{\by}{\mathbf{y}}
\newcommand{\bs}{\mathbf{s}}
\newcommand{\bd}{\mathbf{d}}
\newcommand{\bn}{\mathbf{n}}
\newcommand{\bV}{\mathbf{V}}
\newcommand{\Lcp}{L_{\mathrm{cp}}}
\newcommand{\snrps}{\rho}
\newcommand{\Pd}{P_{\mathrm{d}}}
\newcommand{\Pfa}{P_{\mathrm{fa}}}
\newcommand{\Dmax}{D_{\max}}
\newcommand{\mufour}{\mu_{4,\mathrm{eff}}}

\usepackage{tikz}
\usepackage{eso-pic}

\IEEEoverridecommandlockouts

\begin{document}

\vspace{-16mm}

\title{Waveform Selection for Terahertz-Band UAV-to-UAV Integrated Sensing and Communications: A Comparative Study 
\vspace{-10mm}
}

\author{SAMUEL~SANI}
\affil{Sabanci University, Istanbul, Turkiye}

\author{MIKAIL~ERDEM}
\member{Member, IEEE}
\affil{Hamad Bin Khalifa University, Doha, Qatar}

\author{CHONG~HAN}
\member{Senior Member, IEEE}
\affil{Shanghai Jiao Tong University, Shanghai, China}

\author{KHALID~QARAQE}
\member{Senior Member, IEEE}
\affil{Hamad Bin Khalifa University, Doha, Qatar}

\author{WOLFGANG~GERSTACKER}
\member{Senior Member, IEEE}
\affil{Friedrich-Alexander-Universität Erlangen-Nürnberg, Erlangen, Germany}

\author{OZGUR~GURBUZ}
\member{Senior Member, IEEE}
\affil{Sabanci University, Istanbul, Turkiye}

\vspace{-16mm}

\receiveddate{
\vspace{0mm}
This work was supported in part by the Scientific and Technological Research Council of Turkiye (TUBITAK) under Grants No. 123N547 and 224N014, and in part by the Hamad Bin Khalifa University (HBKU) Research Matching Fund Program (RMFP), 1st Cycle (HBKU-INT-VPR-RMFP-01-8).\\}

\corresp{{\itshape (Corresponding author: S. Sani)} \\
The source codes will be available at \url{https://github.com/samuel-sani/THz-UAV-ISAC-Waveform}.}
\authoraddress{
Samuel~Sani and Ozgur~Gurbuz are with the Faculty of Engineering and Natural Sciences, Sabanci University, Istanbul, 34956, Turkiye (e-mail: [samuel.sani@sabanciuniv.edu]; [ogurbuz@sabanciuniv.edu]).
Mikail~Erdem and Khalid~Qaraqe are with the College of Science and Engineering, Hamad Bin Khalifa University, Doha, 34110, Qatar (e-mail: [merdem@hbku.edu.qa]; [kqaraqe@hbku.edu.qa]).
Chong~Han is with the Terahertz Wireless Communications (TWC) Laboratory, the Cooperative Medianet Innovation Center (CMIC), and the School of Information Science and Electronic Engineering, Shanghai Jiao Tong University, Shanghai 200240, China (e-mail: [chong.han@sjtu.edu.cn]).
Wolfgang~Gerstacker is with the Institute for Digital Communications, Friedrich-Alexander-Universität Erlangen-Nürnberg, Erlangen, 91058, Germany (e-mail: [wolfgang.gerstacker@fau.de]).
}
\vspace{-16mm}

\maketitle

\IEEEpubid{\begin{minipage}{\textwidth}\ \\[12pt] \centering \footnotesize
  This work
\end{minipage}}

\AddToShipoutPicture*{%
  \put(\LenToUnit{0.20\paperwidth},\LenToUnit{-0.60in}){%
    \parbox[b]{\textwidth}{\centering \footnotesize
      This work has been submitted to the IEEE for possible publication.
      Copyright may be transferred without notice, after which this version may no longer be accessible.}%
  }%
}

\begin{abstract}
The Terahertz (THz) band is a promising candidate for 6G integrated sensing and communication (ISAC) applications, allowing high-rate communications and high-resolution sensing.
THz ISAC is especially appealing for uncrewed aerial vehicle (UAV) networks due to the size, weight, and power constraints of UAVs, and the selection of the ISAC waveform is critical for addressing the performance-complexity trade-off in THz UAV scenarios.
This study compares six ISAC waveforms, namely orthogonal frequency division multiplexing (OFDM), discrete Fourier transform spread OFDM (DFT-s-OFDM), time spread OFDM (TS-OFDM), orthogonal time frequency space (OTFS) modulation, orthogonal delay-Doppler division multiplexing (ODDM), and affine frequency division multiplexing (AFDM) for THz UAV ISAC systems. An analytical approximation is derived to link waveform sample statistics, Doppler interference, and receiver distortion to the matched-filter dynamic range. 
Evaluated under common channel, hardware, and receiver models at equal bandwidth, frame duration, and average radiated power, the waveforms deliver similar rates per data symbol when a dominant path is present. In dispersive channels without a dominant path, spreading in DFT-s-OFDM, TS-OFDM, OTFS, ODDM, and AFDM can lower uncoded bit error rates, while OFDM achieves the highest rate per data symbol under linear minimum mean-square error equalization. Lower prefix overhead can nevertheless give ODDM and AFDM higher net rates, with more complex equalization. For sensing, OFDM minimizes data-dependent sidelobes, yielding the widest matched-filter dynamic range for detecting weak targets near strong echoes. Under hardware impairments, DFT-s-OFDM requires the least amplifier back-off, but suffers the highest sensitivity to residual phase noise at wide subcarrier spacings. For a single target without strong competing echoes, the waveforms reach nearly the same maximum ISAC range at equal average radiated power. Waveform selection must therefore account for channel dispersion, prefix overhead, sensing dynamic range, and hardware limits. Consequently, this work provides waveform selection guidelines for various THz UAV ISAC design choices and conditions.
\end{abstract}

\vspace{-4mm}
\section{INTRODUCTION}
\label{sec:intro}

Integrated sensing and communication (ISAC) is envisioned as a key enabler of sixth-generation (6G) mobile networks, in which sensing and communication are jointly designed to assist each other while sharing the same spectrum, hardware, and signal processing resources~\cite{liu2022isac_jsac}. The Terahertz (THz) band (0.1--10\,THz) is a promising candidate for ISAC, as the available bandwidth of several Gigahertz can provide high data rates and fine range resolution~\cite{han2024thzisac}. However, transceiver hardware impairments affect sensing and communication, particularly at these frequencies~\cite{etsi_thz004}, and high propagation losses due to spreading and molecular absorption further limit the range of both functions~\cite{Sekeroglu_2025}.

\IEEEpubidadjcol

THz ISAC is well suited to uncrewed aerial vehicle (UAV) networks, which require high-rate data links and accurate sensing for localization and obstacle avoidance. The tight size, weight, and power constraints of UAVs favor a shared transceiver, while the short THz wavelength enables compact antennas. Within this shared architecture, waveform selection affects communication reliability, sensing performance, and transmitter power efficiency, creating trade-offs that must be assessed together. Existing comparisons, however, differ in their waveform candidates, receiver processing, performance metrics, prefix structures, and hardware operating points. These differences make it difficult to determine which reported advantages arise from waveform structure and under what conditions they support a particular choice. A unified comparison, as studied in this work, is therefore needed to relate these trade-offs to UAV operating requirements by evaluating channel dispersion, prefix overhead, and THz hardware effects within a common link budget.

For our comparative study, six standardized and emerging waveforms are selected: Orthogonal Frequency Division Multiplexing (OFDM), Discrete Fourier Transform (DFT) Spread OFDM (DFT-s-OFDM), Time Spread OFDM (TS-OFDM), Orthogonal Time Frequency Space (OTFS) modulation, Orthogonal Delay-Doppler Division Multiplexing (ODDM), and Affine Frequency Division Multiplexing (AFDM). OFDM and DFT-s-OFDM are adopted in fifth-generation (5G) New Radio (NR)~\cite{ts38211}. For 6G, the Third Generation Partnership Project (3GPP) has agreed on OFDM for downlink and OFDM and DFT-s-OFDM for uplink transmission~\cite{ran1_122_report}. TS-OFDM, the time dual of DFT-s-OFDM, spreads each data symbol across OFDM symbols while retaining the conventional OFDM frame structure, whereas OTFS, ODDM, and AFDM have been proposed for doubly selective channels~\cite{hadani2017otfs,lin2022oddm,bemani2023afdm}. The selected waveforms span distinct spreading structures, ranging from no spreading to frequency-domain, time-domain, two-dimensional delay-Doppler, and chirp-based spreading, and employ either per-symbol or frame-level prefixes.

\subsection{Related Work}
\label{sec:related}

Existing comparisons cover different subsets of these ISAC waveforms under different evaluation criteria. In~\cite{rou2024spm}, OTFS and AFDM are compared with OFDM for ISAC in doubly selective channels, and both are reported to be more robust to Doppler-induced interference. However, similar error performance is observed across different unitary precodings, including OTFS, with iterative detection at high mobility in~\cite{thaj2022upsc}. For THz communication under phase noise, DFT-s-OFDM is favored in~\cite{tarboush2022}, whereas single-carrier transmission with frequency domain equalization is recommended for power-limited links in~\cite{sarajlic2023subthz}. For THz ISAC, OFDM is suggested for low-mobility scenarios, whereas DFT-spread OTFS is recommended for high-mobility scenarios in~\cite{han2024thzisac}. The differing waveform preferences reported in these studies highlight the importance of the receiver processing, prefix configuration, and hardware operating conditions in comparative waveform evaluation.

For communication, the achievable diversity order depends on the waveform structure and the detector. For single-antenna links over doubly selective channels with maximum likelihood detection, AFDM can achieve full diversity with suitable chirp parameters~\cite{bemani2023afdm}, whereas uncoded OTFS has an asymptotic diversity order of one, although its error probability decays with a steeper slope over a finite signal-to-noise ratio (SNR) range~\cite{surabhi2019}. Linear precoding across subcarriers exploits multipath diversity in OFDM~\cite{liu2003lcp}. Under minimum mean square error (MMSE) equalization, the post-equalization signal-to-interference-plus-noise ratio (SINR) is governed by a harmonic mean relation for single-carrier transmission~\cite{tajer2010}. These results motivate an examination of the implications of this relation for the different spreading structures considered here, particularly the distinction between uncoded detection performance and achievable rate under linear equalization.

For sensing, the random data carried by a frame cause sidelobes that can mask weak targets in the presence of strong echoes. For quadrature amplitude modulation (QAM) and phase-shift keying (PSK), among orthonormal waveforms with a cyclic prefix (CP), OFDM minimizes the expected integrated sidelobe level, the sum of the mean squared magnitudes of the periodic autocorrelation over all nonzero delays~\cite{liu2025ofdm_sidelobe}. An approximate expression for the peak-to-pedestal dynamic range of OFDM is given in~\cite{du2026wiener}. The sensing properties of OFDM, OTFS, and AFDM are analyzed in~\cite{rou2026af}, with OFDM exhibiting favorable delay sidelobes and ranging response, whereas OTFS and AFDM balance delay and Doppler response. These findings motivate a common characterization of the magnitude and range-Doppler distribution of data-dependent sidelobes across the selected waveforms and their implications for sensing dynamic range and detection of weak targets.

Regarding hardware impairments, phase noise causes a correctable common phase error and residual intercarrier interference (ICI) in OFDM~\cite{petrovic2007pn}. When the transmitter and the colocated sensing receiver share an oscillator, the phase noise of the echo depends on the target range~\cite{keskin2023pn}. In~\cite{mcwade2026}, OTFS is reported to outperform OFDM under phase noise in a system aided by reconfigurable intelligent surfaces. However, the THz transmission comparisons in~\cite{tarboush2022,sarajlic2023subthz} cover communication only, while the THz UAV ISAC work in~\cite{zhang2025uavthzisac} addresses transceiver design, including hybrid beamforming, power-efficient waveform design, and channel state information acquisition, rather than comparative waveform selection. These studies motivate a comparative evaluation of how THz hardware impairments affect communication and sensing performance, and consequently, waveform selection.

\vspace{-2mm}
\subsection{Contributions}
\label{sec:contrib}

In this work, we investigate waveform selection for THz UAV-to-UAV ISAC across line-of-sight (LoS)-dominated, doubly selective, and street canyon channels under a unified transceiver framework and common link budget. The main contributions are as follows:

\begin{itemize}
\item We develop a unified transceiver framework to compare OFDM, DFT-s-OFDM, TS-OFDM, OTFS, ODDM, and AFDM across different channel conditions at equal bandwidth, frame duration, and average radiated power.

\item We evaluate communication performance and clarify the trade-off between uncoded error-rate diversity and achievable rate, showing analytically that spreading cannot improve per-symbol rates over OFDM under linear MMSE equalization with a common prefix.

\item We analyze monostatic THz UAV sensing performance and derive an analytical approximation for the matched-filter dynamic range that accounts for data-dependent sidelobes, Doppler-induced interference, and receiver distortion. 

\item We assess THz hardware impairments, including operation under amplifier back-off, phase noise, and carrier frequency offset, and evaluate the joint ISAC link budget to quantify how amplifier back-off limits the maximum ISAC range.

\item We formulate waveform selection guidelines for THz UAV ISAC systems from our comprehensive performance evaluation, organized by communication and sensing requirements, channel conditions, and hardware resources.
\end{itemize}

The remainder of the paper is organized as follows. Section~\ref{sec:system} describes the system model and defines the performance metrics. Section~\ref{sec:perf} presents numerical results. Section~\ref{sec:disc} provides waveform selection guidelines. Section~\ref{sec:concl} concludes the paper, and Appendices~\ref{app:div}--\ref{app:cfar} provide supporting derivations.

Throughout the paper, bold lowercase and uppercase letters denote vectors and matrices, respectively. The superscripts $(\cdot)^*$, $(\cdot)^T$, and $(\cdot)^H$ denote complex conjugation, transposition, and Hermitian transposition, respectively. The matrix $\bI_N$ is the $N\times N$ identity matrix, and $\bF_M$ is the $M\times M$ unitary DFT matrix, with $[\bF_M]_{m,n}=e^{-j2\pi mn/M}/\sqrt{M}$ for $m,n=0,\dots,M-1$. The operator $\vect(\cdot)$ stacks the columns of a matrix into a vector, and a single index on a matrix refers to its vectorized form, $X_\ell=[\vect(\bX)]_\ell$. The operators $\otimes$ and $\diag(\cdot)$ denote the Kronecker product and the formation of a diagonal matrix from a vector, respectively. The notation $\mathcal{CN}(\mathbf 0,\bm\Sigma)$ denotes the zero-mean circularly symmetric complex Gaussian distribution with covariance $\bm\Sigma$.

\section{SYSTEM MODEL}
\label{sec:system}
\begin{figure*}[!t]
\centering
\includegraphics[width=\textwidth]{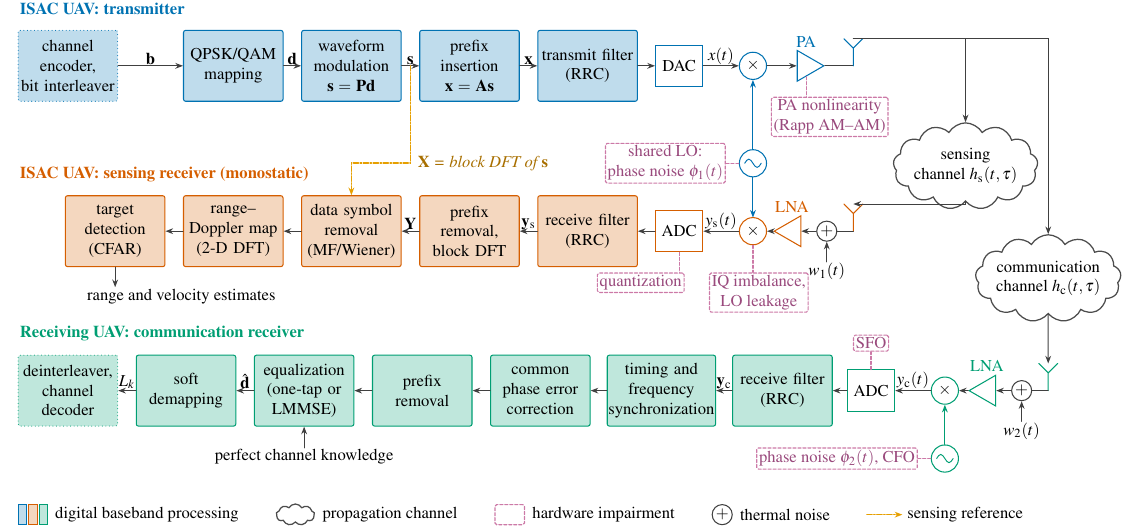}
\caption{Transceiver architecture of the monostatic ISAC UAV and the receiving UAV. Dotted blocks represent channel coding, bit interleaving, deinterleaving, and decoding; dashed blocks indicate hardware impairments.}
\label{fig:system}
\end{figure*}

OFDM, DFT-s-OFDM, TS-OFDM, OTFS, ODDM, and AFDM are compared in a THz UAV-to-UAV ISAC system, in which an ISAC UAV operates as a monostatic transceiver and other UAVs serve as communication receivers or sensing targets. The ISAC UAV transmits each frame to the receiving UAV and processes the corresponding echoes to estimate the range and velocity of reflectors. As shown in Fig.~\ref{fig:system}, the transmitter and the sensing receiver of the ISAC UAV share a common local oscillator (LO), whereas the receiving UAV has its own LO.

\begin{figure*}[!t]
\centering
\includegraphics[width=\textwidth]{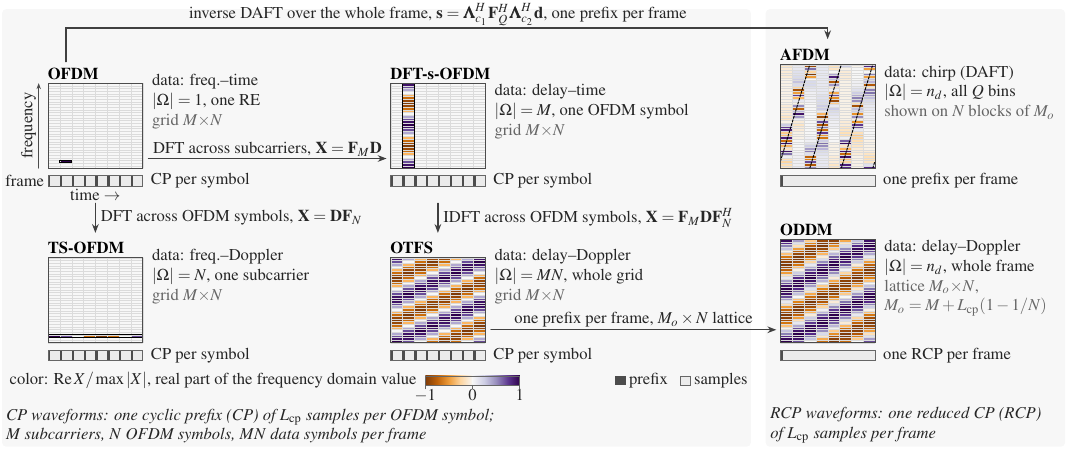}
\caption{Real part of the frequency domain representation of a single data symbol for each waveform, organized by the transform mapping OFDM to each candidate, along with the corresponding prefix layouts.}
\label{fig:waveforms}
\end{figure*}
\vspace{-4mm}
\subsection{Frame Structure and Waveforms}
\label{sec:signal}

Fig.~\ref{fig:waveforms} shows the spreading of one data symbol and the prefix layout of each waveform. For a frame of $n_f$ samples at sampling rate $f_s$, the reference OFDM frame contains $N$ OFDM symbols, each using $M$ subcarriers with spacing $\Delta f=f_s/M$ and a CP of $\Lcp$ samples, resulting in $n_f=N(M+\Lcp)$.

Within this frame, each waveform carries a data vector $\bd=[d_1,\dots,d_{n_d}]^T$, where $n_d$ depends on the prefix allocation. The entries are independent, zero-mean, Gray-mapped quadrature phase-shift keying (QPSK) or QAM symbols of a bit-interleaved coded modulation (BICM) scheme~\cite{caire1998bicm}, as in 5G NR~\cite{ts38212}, with unit average power $\E[|d_i|^2]=1$, zero pseudovariance $\E[d_i^2]=0$, and kurtosis $\mu_4=\E[|d_i|^4]$. Each data symbol carries $Q_m$ coded bits from the sequence $\mathbf b$.

To form the transmitted frame, a unitary precoder $\bP\in\C^{n_d\times n_d}$, with $\bP^H\bP=\bI_{n_d}$, maps $\bd$ to the time domain samples $\bs=\bP\bd$, and a prefix operator $\bA\in\C^{n_f\times n_d}$ inserts the prefix to form
\begin{equation}
\bx=\bA\bP\bd.
\label{eq:tx}
\end{equation}
For the independent, zero-mean, unit-power data symbols, the unitary precoder gives samples of unit average power; prefix insertion copies the corresponding samples.

OFDM, DFT-s-OFDM, TS-OFDM, and OTFS (the CP waveforms) use a CP for each OFDM symbol and carry $n_d=MN$ data symbols per frame. By contrast, ODDM and AFDM use a single reduced CP (RCP) per frame~\cite{raviteja2019rcp} and are referred to as RCP waveforms. AFDM uses a prefix of $\Lcp$ samples, giving $n_d=n_f-\Lcp$. To maintain an integer number of samples per block on its $N$-block lattice, ODDM uses a prefix of $L_{\mathrm o}=N\lceil\Lcp/N\rceil$ samples, giving $n_d=n_f-L_{\mathrm o}$ (which coincides with $n_f-\Lcp$ whenever $N$ divides $\Lcp$). Omitting the per-symbol CPs allows additional data symbols within the same frame duration.

For expressing the waveform mappings, the data symbols and time domain samples of the CP waveforms are arranged in $\bD,\bS\in\C^{M\times N}$, with $\bd=\vect(\bD)$ and $\bs=\vect(\bS)$. For every CP waveform, the resource elements (REs) of this reference grid are the entries of $\bX=\bF_M\bS$, which are the frequency domain values before prefix insertion. ODDM uses the same layout with $\bD,\bS\in\C^{M_o\times N}$, where $M_o=n_d/N$, and $\bX=\bF_{M_o}\bS$. AFDM treats its $Q=n_d$ samples as one block. For DFT-s-OFDM, the DFT spreading spans all $M$ subcarriers~\cite{myung2006scfdma}. The time domain samples and frequency domain values of the waveforms are
\begin{equation}
\begin{array}{@{}l@{\quad}r@{}l@{\qquad}r@{}l@{}}
\text{OFDM} & \bS&{}=\bF_M^H\bD, & \bX&{}=\bD,\\
\text{DFT-s-OFDM} & \bS&{}=\bD, & \bX&{}=\bF_M\bD,\\
\text{TS-OFDM} & \bS&{}=\bF_M^H\bD\bF_N, & \bX&{}=\bD\bF_N,\\
\text{OTFS} & \bS&{}=\bD\bF_N^H, & \bX&{}=\bF_M\bD\bF_N^H,\\
\text{ODDM} & \bS&{}=\bD\bF_N^H, & \bX&{}=\bF_{M_o}\bD\bF_N^H,\\
\text{AFDM} & \bs&{}=\bm\Lambda_{c_1}^H\bF_Q^H\bm\Lambda_{c_2}^H\bd, & \tilde\bx&{}=\bF_Q\bs.
\end{array}
\label{eq:precoders}
\end{equation}
The corresponding frequency bin spacings are $f_s/M_o$ for ODDM and $f_s/Q$ for AFDM, while the CP waveforms use the RE grid of the reference OFDM numerology. The OTFS mapping assumes rectangular pulses~\cite{hadani2017otfs,raviteja2019rcp}. ODDM uses the same precoder in its sampled representation, but on the $M_o\times N$ lattice with one prefix per frame, with the common transmit filter used in place of the waveform-specific pulse. With this sampled representation and common transmit filter, ODDM coincides with RCP OTFS~\cite{raviteja2019rcp,lin2022oddm}.

For AFDM, the precoder $\bP$ is the inverse Discrete Affine Fourier Transform with chirp parameters $c_1$ and $c_2$, where $\bm\Lambda_c=\diag(e^{-j2\pi cn^2})$, $n=0,\dots,Q-1$~\cite{bemani2023afdm}. The parameter $c_1=[2(\alpha_{\max}+k_\nu)+1]/(2Q)$ accommodates Doppler shifts of up to $\alpha_{\max}$ bins of width $f_s/Q$, with a guard of $k_\nu$ bins for fractional Doppler. AFDM uses a chirp-periodic prefix. The chosen $c_1$ makes $2Qc_1$ an integer, so the prefix reduces to an ordinary CP for the even values of $Q$ considered here~\cite{bemani2023afdm}. Moreover, $\gcd(2Qc_1,Q)=1$ holds for the evaluated grids, yielding flat Fourier support across the entire frame.

The frequency domain representations of~\eqref{eq:precoders} also provide a common description of data symbol spreading. Let $\bW$ be the unitary map from $\bd$ to the frequency domain values, $\bW=(\bI_N\otimes\bF_M)\bP$ for the CP waveforms, $\bW=(\bI_N\otimes\bF_{M_o})\bP$ for ODDM, and $\bW=\bF_Q\bP$ for AFDM. Under this mapping, the set of frequency domain entries over which data symbol $i$ is spread is $\Omega_i=\{\ell:W_{\ell i}\neq0\}$. Each data symbol occupies the same number of entries, denoted by $|\Omega|$. The spreading factors are $1$, $M$, $N$, $MN$, $n_d$, and $n_d$ for OFDM, DFT-s-OFDM, TS-OFDM, OTFS, ODDM, and AFDM, respectively. For all six waveforms, the power is distributed equally over these entries, $|W_{\ell i}|^2=1/|\Omega|$ on $\Omega_i$. The five waveforms that spread data symbols over multiple entries are referred to as the precoded waveforms.

Using the root-raised-cosine (RRC) pulse $\psi(t)$, the ISAC UAV transmits the frame $\bx$ as the baseband signal
\begin{equation}
x(t)=\sum\nolimits_{m=0}^{n_f-1}x[m]\,\psi(t-m/f_s).
\label{eq:xt}
\end{equation}

\subsection{Communication and Sensing Channels}
\label{sec:channel}

\begin{figure*}[!t]
\centering
\begin{minipage}[t]{0.32\textwidth}
    \vspace{0pt}
    \centering
    \subfloat[LoS communication\label{fig:scenario_los}]{%
        \includegraphics[width=\linewidth]{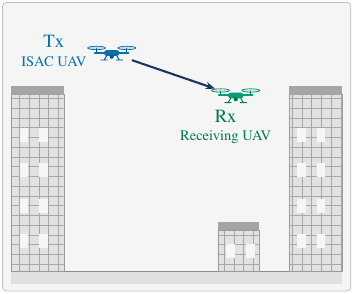}}
\end{minipage}
\hfill
\begin{minipage}[t]{0.32\textwidth}
    \vspace{0pt}
    \centering
    \subfloat[Blocked-LoS communication\label{fig:scenario_blocked}]{%
        \includegraphics[width=\linewidth]{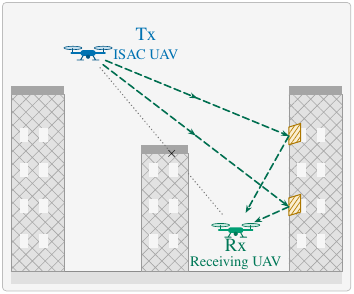}}
\end{minipage}
\hfill
\begin{minipage}[t]{0.32\textwidth}
    \vspace{0pt}
    \centering
    \subfloat[Monostatic sensing\label{fig:scenario_sensing}]{%
        \includegraphics[width=\linewidth]{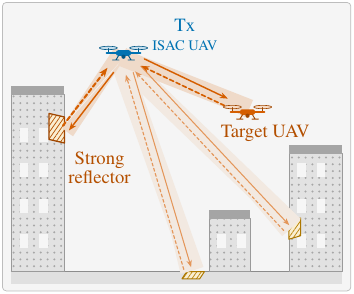}}
\end{minipage}

\par\smallskip
\includegraphics[width=0.94\textwidth]{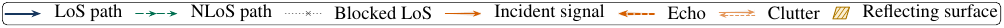}

\caption{Separately evaluated UAV-to-UAV ISAC scenarios. Sensing in (c) considers echoes from the target UAV and static reflectors.}
\label{fig:scenario}
\vspace{-4mm}
\end{figure*}

The communication and sensing channels are first described without transceiver impairments. The communication channel $h_{\mathrm c}(t,\tau)$ in Fig.~\ref{fig:system} consists of propagation paths, indexed by $p$ and characterized by delay $\tau_p$, Doppler shift $\nu_p$, and complex gain $g_p$. After matched RRC filtering and sampling at rate $f_s$, the received samples are represented by $\by_{\mathrm c}=\bH_{\mathrm c}\bx+\bn_{\mathrm c}$, where the noise vector $\bn_{\mathrm c}$ is distributed as $\mathcal{CN}(\mathbf 0,\sigma^2\bI_{n_f})$ and $\snrps=1/\sigma^2$ is the nominal per-sample SNR.

The time-varying channel impulse response, the continuous-time received signal, and the entries $H_{\mathrm{c},n,m}$ of the sampled channel matrix $\bH_{\mathrm c}\in\C^{n_f\times n_f}$ are
\begin{subequations}
\begin{align}
h_{\mathrm c}(t,\tau)&=\sum_{p}g_p\,e^{j2\pi\nu_pt}\,\delta(\tau-\tau_p),\label{eq:hc}\\
y_{\mathrm c}(t)&=\sum_{p}g_p\,e^{j2\pi\nu_pt}\,x(t-\tau_p)+w_2(t),\label{eq:channel}\\
H_{\mathrm{c},n,m}&=\sum_{p}g_p\,e^{j2\pi\nu_pn/f_s}\,q\big((n-m)/f_s-\tau_p\big).\label{eq:Hc}
\end{align}
\end{subequations}
In~\eqref{eq:channel}, $w_2(t)$ denotes the thermal noise of the receiving UAV. The raised-cosine pulse $q(t)$ is obtained by cascading the transmit and receive RRC filters. In the sampled channel approximation, the Doppler rotation of each path is applied at the output sample time. The delays and Doppler shifts are not restricted to the delay and Doppler grids of the waveforms.

The communication channel follows either a stochastic multipath model or a geometry-based stochastic channel model (GBSM) of the street canyon in Fig.~\ref{fig:scenario}(a)--(b). The stochastic model allows controlled variation of delay and Doppler dispersion, whereas the street canyon GBSM relates the propagation paths to UAV geometry. The stochastic multipath model has unit ensemble-average channel power, and its parameters are the Rician factor $K$, the number of reflected paths $P$, the root-mean-square (rms) delay spread $\tau_{\mathrm{rms}}$, and the speed $v$ of the receiving UAV, with the ISAC UAV hovering. The LoS path ($p=0$) has zero delay, and the reflected paths ($p=1,\dots,P$) have delays uniformly distributed on $[0,\tau_{\max})$ with $\tau_{\max}=5\tau_{\mathrm d}$, where $\tau_{\mathrm d}$ is the power delay decay constant. For a given realization of the path delays, the path gains are
\begin{subequations}
\label{eq:gains}
\begin{align}
g_0&=\sqrt{\frac{K}{K+1}}\,e^{j\varphi_0},\\
g_p&\sim\mathcal{CN}\Big(0,\frac{1}{K+1}\,\frac{e^{-\tau_p/\tau_{\mathrm d}}}{\sum_{p'=1}^{P}e^{-\tau_{p'}/\tau_{\mathrm d}}}\Big),
\end{align}
\end{subequations}
where $\varphi_0$ is uniform on $[0,2\pi)$ and the decay constant $\tau_{\mathrm d}$ is chosen such that the ensemble-average power delay profile of all paths has the rms delay spread $\tau_{\mathrm{rms}}$. The stochastic model assumes perfect LoS Doppler compensation and models the residual Doppler shifts of the reflected paths as $\nu_p=\nu_{\max}\cos\theta_p$, with $\theta_p$ uniformly distributed on $[0,2\pi)$. Here, the angle $\theta_p$ between the arrival direction of path $p$ and the velocity vector of the receiving UAV is uniformly distributed on $[0,2\pi)$, and the maximum Doppler shift is $\nu_{\max}=v/\lambda$. The wavelength is $\lambda=c_0/f_c$, where $c_0$ is the speed of light and $f_c$ is the carrier frequency. Without a LoS path, $K=0$ and the delays are measured relative to the path with the smallest delay.

For the street canyon in Fig.~\ref{fig:scenario}(a)--(b), the propagation paths are generated using the environment-aware UAV THz GBSM in~\cite{almuallim_gbsm}. In Fig.~\ref{fig:scenario}(a), each realization contains the LoS path and one reflection path via each rough surface tile on the two building walls and the ground; while the LoS path is omitted in the blocked configuration of Fig.~\ref{fig:scenario}(b). The LoS amplitude is inversely proportional to the path length, while the amplitude of a path via a tile is inversely proportional to the product of the distances from the ISAC UAV to the tile and from the tile to the receiving UAV. The path amplitudes also account for the transmit and receive antenna gains in the corresponding path directions and for gaseous absorption over the path length, which is calculated using the model of the International Telecommunication Union (ITU)~\cite{itur_p676}. For each path via a tile, the scattering amplitude is calculated using the Beckmann--Kirchhoff physical optics model~\cite{beckmann1963}. The assumed antenna patterns have Gaussian main lobes and a sidelobe floor, with a random pointing error applied to each antenna boresight. After accounting for the propagation and antenna factors, the path gains of each canyon channel realization are normalized such that $\sum_p|g_p|^2=1$. The canyon realizations are compared at equal per-sample SNR, independently of the distance-dependent link budget.

The sensing channel $h_{\mathrm s}(t,\tau)$ in Fig.~\ref{fig:system} is modeled using point reflectors that represent the target and static scatterers, such as the building in Fig.~\ref{fig:scenario}(c). Reflector $u$ has range $R_u$ and radial velocity $v_u$ relative to the ISAC UAV, with positive velocity indicating approach. The corresponding echo has complex gain $a_u$, delay $\tau_u=2R_u/c_0$, and Doppler shift $\nu_u=2v_u/\lambda$. Applying the same filtering and sampling results in $\by_{\mathrm s}=\bH_{\mathrm s}\bx+\bn_{\mathrm s}$, where $\bn_{\mathrm s}$ has the same distribution as $\bn_{\mathrm c}$. The expressions for $h_{\mathrm s}(t,\tau)$, $y_{\mathrm s}(t)$, and $\bH_{\mathrm s}\in\C^{n_f\times n_f}$ follow from~\eqref{eq:hc}--\eqref{eq:Hc} with $a_u$, $\tau_u$, $\nu_u$, and the thermal noise $w_1(t)$ of the sensing receiver in place of $g_p$, $\tau_p$, $\nu_p$, and $w_2(t)$, respectively. A nonfluctuating target is assumed, with a fixed gain magnitude $|a_u|$ and a phase that is uniformly distributed and independent across frames. Static scatterers likewise have uniformly distributed phases and zero Doppler shifts, since the ISAC UAV hovers in all evaluated scenarios.

The link budget relates propagation distance to the per-sample SNR of the communication and sensing channels. For the equal average power comparison, the ISAC UAV transmits the same average power $P_{\mathrm{avg}}$ with every waveform. The transmit and receive antennas each have a linear gain $G_{\mathrm a}$, and the noise power in the sampled bandwidth is $P_{\mathrm N}=k_{\mathrm B}T_0Ff_s$, with Boltzmann's constant $k_{\mathrm B}$, the reference temperature $T_0=290$\,K, and the noise factor $F$ in linear units. With the gaseous absorption coefficient $\kappa$ expressed in decibels per meter~\cite{itur_p676}, the per-sample SNRs for the communication link of distance $r$ and the echo from reflector $u$ with radar cross section (RCS) $\sigma_{\mathrm{RCS},u}$ are
\begin{subequations}
\label{eq:budget}
\begin{align}
\snrps_{\mathrm c}&=\frac{P_{\mathrm{avg}}G_{\mathrm a}^2}{P_{\mathrm N}}\Big(\frac{\lambda}{4\pi r}\Big)^2 10^{-\kappa r/10},\\
\snrps_{\mathrm{s},u}&=\frac{P_{\mathrm{avg}}G_{\mathrm a}^2}{P_{\mathrm N}}\,\frac{\lambda^2\sigma_{\mathrm{RCS},u}}{(4\pi)^3R_u^4}\,10^{-2\kappa R_u/10}.
\end{align}
\end{subequations}
The communication link budget applies to the normalized stochastic multipath channel model, with $\snrps_{\mathrm c}$ setting the mean received per-sample SNR $\snrps$. No additional blockage loss is included in the non-line-of-sight (NLoS) profile, allowing the effects of channel dispersion to be compared at equal mean received power.

\subsection{Receiver Processing}
\label{sec:rx}

All six waveforms use a common receiver framework, as illustrated in Fig.~\ref{fig:system}. For one-tap equalization and sensing, processing is performed over individual OFDM symbols ($M_{\mathrm b}=M$) for the CP waveforms and over $N$ equal blocks of $M_{\mathrm b}=n_d/N$ samples for ODDM (with $M_{\mathrm b}=M_o$) and AFDM (where $N$ divides $\Lcp$ on the evaluated one-tap and sensing grids). The corresponding block duration $T_{\mathrm b}$ is $(M+\Lcp)/f_s$ for the CP waveforms and $M_{\mathrm b}/f_s$ for ODDM and AFDM.

The communication receiver synchronizes to the path with the smallest delay and compensates the Doppler shift of the LoS path or that of the strongest path when the LoS is blocked in the street canyon. In the stochastic multipath model without LoS, the Doppler shifts of the reflected paths are symmetrically distributed about zero and are left uncompensated. Under phase noise, the common phase error (CPE) is corrected over intervals of $M$ samples for all six waveforms, independently of the block size $M_{\mathrm b}$ used for equalization and sensing. A genie-aided estimate is obtained from the correlation of received samples with the known transmitted samples~\cite{petrovic2007pn}, whereas a practical receiver typically estimates the CPE from pilots such as 5G NR phase tracking reference signals (PT-RS).

For communication, the prefix covers the maximum path delay and the effective temporal spread of $q(t)$. With the prefix insertion matrix $\bA$ in~\eqref{eq:tx} and the $n_d\times n_f$ prefix removal matrix $\bR$, the effective channel is $\tilde\bH_{\mathrm c}=\bR\bH_{\mathrm c}\bA$. In the absence of transceiver impairments, the received signal after prefix removal is
\begin{equation}
\tilde\by_{\mathrm c}=\bR\by_{\mathrm c}=\tilde\bH_{\mathrm c}\bP\bd+\bR\bn_{\mathrm c}.
\label{eq:rx_eff}
\end{equation}
Both one-tap and full linear minimum mean square error (LMMSE) equalization are evaluated for all six waveforms with perfect channel state information (CSI). The one-tap equalizer computes one MMSE coefficient per frequency bin from the block-averaged channel response~\cite{falconer2002}, using overlap-save processing for ODDM and AFDM in which overlapping windows are equalized and only the central $M_{\mathrm b}$ samples of each window are retained. The full LMMSE estimate is
\begin{equation}
\hat\bd=(\bP^H\tilde\bH_{\mathrm c}^H\tilde\bH_{\mathrm c}\bP+\sigma^2\bI)^{-1}\bP^H\tilde\bH_{\mathrm c}^H\tilde\by_{\mathrm c}.
\label{eq:lmmse}
\end{equation}

For sensing, the transmitted frame serves as the reference. DFTs of the corresponding blocks of $\bs$ and $\by_{\mathrm s}$ after prefix removal from the received frame yield $\bX$ and $\bY$, respectively. For AFDM, $\bX$ contains the block spectra, whereas $\tilde\bx$ in~\eqref{eq:precoders} denotes the spectrum of the entire frame. For the CP waveforms, a prefix longer than the largest echo delay prevents interblock interference, leaving Doppler-induced ICI. With a single prefix per frame, echoes from the preceding block can enter the first samples of an ODDM or AFDM block, and these contributions are not accounted for in the blockwise sensing reference. For $0\leq\tau_uf_s<M_{\mathrm b}$, the resulting echo peak-power reduction is approximated by the block-overlap factor $(1-\tau_uf_s/M_{\mathrm b})^2$.

For each entry $(k,n)$, the matched filter (MF) forms the sensing-grid coefficient $\hat H_{k,n}=Y_{k,n}X_{k,n}^*$ and the Wiener filter forms $\hat H_{k,n}=Y_{k,n}X_{k,n}^*/(|X_{k,n}|^2+1/\snrps_{\mathrm s})$, where $\snrps_{\mathrm s}$ is the per-sample SNR of the strongest echo, assumed known~\cite{du2026wiener}. An inverse DFT across frequency and a DFT across blocks, applied after zero padding of their inputs by factors of 2 and 4, respectively, form the range-Doppler power map without windowing,
\begin{equation}
\chi_{l,m}=\Big|\sum_{n=0}^{N-1}\sum_{k=-\lfloor M_{\mathrm b}/2\rfloor}^{\lceil M_{\mathrm b}/2\rceil-1}\hat H_{k,n}\,e^{j\pi kl/M_{\mathrm b}}\,e^{-j\pi nm/(2N)}\Big|^2,
\label{eq:rdmap}
\end{equation}
with the bin index $k$ taken modulo $M_{\mathrm b}$, range cells $l=0,\dots,2M_{\mathrm b}-1$, and Doppler cells $m=-2N,\dots,2N-1$.

A two-dimensional cell-averaging constant false-alarm rate (CFAR) detector compares each map cell with the mean of the available training cells outside its guard region (using the interior count $N_t$ away from delay boundaries), scaled to set the nominal false-alarm probability $\Pfa$~\cite{finn1968cfar}, and retains local maxima. The guard region covers the main lobe of an off-grid echo, excluding that main lobe from the noise estimate at its peak. Parabolic interpolation of the logarithmic map values of the neighboring cells refines a detected cell $(l,m)$ to $(\hat l,\hat m)$, which yields the delay $\hat\tau=\hat l/(2f_s)$, the Doppler shift $\hat\nu=\hat m/(4NT_{\mathrm b})$, and the estimates
\begin{equation}
\hat R=\frac{c_0\hat\tau}{2},\qquad\hat v=\frac{\lambda\hat\nu}{2}.
\label{eq:est}
\end{equation}

\subsection{Hardware Effects}
\label{sec:arch}

The six waveforms share a common hardware model based on the report of the European Telecommunications Standards Institute (ETSI)~\cite{etsi_thz004}. The model's main components are shown in Fig.~\ref{fig:system}. At the transmitter of the ISAC UAV, the frame is shaped by an RRC filter, converted by an ideal digital-to-analog converter (DAC), and upconverted by a mixer driven by the LO. The upconverted signal then passes through the power amplifier (PA), modeled by the Rapp amplitude-to-amplitude (AM--AM) characteristic $|y|=G|x|/[1+(G|x|/V_{\mathrm{sat}})^{2p_{\mathrm R}}]^{1/(2p_{\mathrm R})}$, with gain $G$, normalized saturation amplitude $V_{\mathrm{sat}}$, smoothness $p_{\mathrm R}$, and no amplitude-to-phase (AM--PM) distortion~\cite{etsi_thz004,rapp1991}. The PA nonlinearity is applied to the oversampled complex baseband signal to account for spectral regrowth, and its operating point is controlled by the input back-off $\mathrm{IBO}=10\log_{10}[(V_{\mathrm{sat}}/G)^2/P_{\mathrm{in}}]$, with corresponding output back-off $\mathrm{OBO}=10\log_{10}(V_{\mathrm{sat}}^2/P_{\mathrm{out}})$ for mean input and output powers $P_{\mathrm{in}}$ and $P_{\mathrm{out}}$ under the same normalization.

The sensing and communication receivers use the same front-end architecture. Receiver noise, accounting for the noise figure, is modeled as additive white Gaussian noise at the input of the low-noise amplifier (LNA). A mixer driven by the LO downconverts the signal, and an analog-to-digital converter (ADC) samples the signal before matched RRC filtering. Phase noise is introduced by the LOs driving the transmitter and receiver mixers. In-phase and quadrature (IQ) imbalance and LO leakage act at the sensing receiver mixer, and quantization acts at its ADC. A residual carrier frequency offset (CFO) acts at the communication receiver mixer and a sampling frequency offset (SFO) at its ADC. Each hardware impairment is evaluated separately.

The independent LO and sampling clock of the receiving UAV introduce CFO and SFO, respectively, measured relative to those of the ISAC UAV. The phase noise processes $\phi_1(t)$ and $\phi_2(t)$ of the two LOs are independent with the same two-sided power spectral density (PSD) $S_\phi(f)=\mathcal{L}(|f|)$, where $\mathcal{L}(f)$ denotes the linear representation of a simplified 300\,GHz single-sideband (SSB) user equipment (UE) mask from~\cite{etsi_thz004}: $-78.4$\,dBc/Hz up to 1\,MHz, $-20$\,dB/decade to 100\,MHz, and $-118.4$\,dBc/Hz beyond. For a path with delay $\tau$, the resulting phase noise at the communication receiver is $\phi_1(t-\tau)-\phi_2(t)$. The sensing receiver shares the transmitter's LO and clock, so its phase noise is $\phi_1(t-\tau)-\phi_1(t)$ with PSD $4\sin^2(\pi f\tau)S_\phi(f)$, accounting for the range correlation effect through the suppression of slow phase variations at short delays~\cite{keskin2023pn}.

\subsection{Performance Metrics}
\subsubsection{Communication: Error Performance and Achievable Rate}
\label{sec:mcomm}

Uncoded bit error rate (BER) is evaluated from the equalized symbols, after least-squares scalar gain correction $a=\bd^H\hat\bd/\|\bd\|_2^2$ in the hardware evaluations. The error vector magnitude (EVM) in decibels is computed by averaging in linear units over frames as $10\log_{10}\E[\|\hat\bd/a-\bd\|_2^2/n_d]$. To evaluate the achievable rate, the bias-corrected estimates and their per-symbol error variances are used to compute Gaussian log-likelihood ratios (LLRs) in the BICM demapper. Let $L_k$ denote the LLR of coded bit $b_k$, with positive values favoring $b_k=0$. With unit scaling of the decoding metric, the generalized mutual information (GMI) per symbol is
\begin{equation}
\mathrm{GMI}_1=\sum_{k=1}^{Q_m}\Big(1-\E\big[\log_2\big(1+e^{-(1-2b_k)L_k}\big)\big]\Big),
\label{eq:gmi}
\end{equation}
where the expectation is over bits, noise, and channel realizations. Assuming codewords span many channel realizations, $\mathrm{GMI}_1$ is an achievable rate of BICM with mismatched decoding based on these LLRs~\cite{martinez2009bicm} and is bounded above by both the GMI optimized over the scaling factor and the constellation-constrained mutual information. For a modulation and coding scheme (MCS) with code rate $r_{\mathrm c}$, the GMI threshold is the per-sample SNR at which $\mathrm{GMI}_1$ reaches $r_{\mathrm c}Q_m$. The net rate accounts for the prefix overhead and is expressed in information bits per frame. The net rate threshold of a waveform is the SNR at which $n_d\,\mathrm{GMI}_1$ reaches the net rate of the CP waveforms with the same MCS.

When the effective channel is diagonal in the frequency domain, i.e., applies one complex gain per RE, the effect of spreading on SINR can be expressed through a harmonic mean. For the CP waveforms, a channel constant within each OFDM symbol and with maximum excess delay accommodated by the CP has gain $\xi_\ell$ on RE $\ell$. The SINR $\gamma_i$ of data symbol $i$ after LMMSE equalization in~\eqref{eq:lmmse} and bias correction satisfies
\begin{equation}
1+\gamma_i=\Big[\frac{1}{|\Omega|}\sum_{\ell\in\Omega_i}\frac{1}{1+\snrps|\xi_\ell|^2}\Big]^{-1},
\label{eq:hm}
\end{equation}
the harmonic mean of $1+\snrps|\xi_\ell|^2$ over the set $\Omega_i$ of the $|\Omega|$ REs that carry data symbol $i$ (see Appendix~\ref{app:div}). This relation extends the single-carrier result~\cite{tajer2010} to equal-power spreading.

For ODDM and AFDM, a channel constant over the entire frame is diagonalized by the DFT of the frame after removal of a sufficiently long prefix. Unlike the blockwise frequency domain representation of ODDM in Subsection~\ref{sec:signal}, the full-frame DFT representation yields a spreading factor of $|\Omega|=M_o$ for ODDM, whereas AFDM retains $|\Omega|=n_d$, as shown in Appendix~\ref{app:div}. Under these conditions,~\eqref{eq:hm} also applies to the RCP waveforms.

In the absence of interference from other data symbols, the MF output SNR of data symbol $i$ is $\snrps[\bP^H\bG\bP]_{ii}$, where $\bG=\tilde\bH_{\mathrm c}^H\tilde\bH_{\mathrm c}$, and its average over $i$ equals $\snrps\tr(\bG)/n_d$ since $\bP$ is unitary. As the QPSK BER is convex in SNR, the conditional matched filter bound (MFB) at this average SNR provides a lower bound on the conditional uncoded QPSK BER. Averaging over channel realizations yields the MFB used for comparison, whose SNR gap to OFDM bounds the uncoded BER gain at a given BER for a common effective channel and prefix.

Although spreading can improve uncoded error performance, it does not increase the joint mutual information for Gaussian inputs under a common effective channel and prefix structure. For a unitary precoder $\bP$, the matrices $\bI+\snrps\bP^H\bG\bP$ and $\bI+\snrps\bG$ have the same eigenvalues, hence equal log-determinants and equal traces of their inverses. Unitary precoding thus redistributes the LMMSE estimation error among the data symbols without changing the total error. Under the diagonal channel assumptions of~\eqref{eq:hm}, the LMMSE $\mathrm{MSE}_i$ of data symbol $i$ before bias correction is the average of the per-RE errors $(1+\snrps|\xi_\ell|^2)^{-1}$ over $\Omega_i$. This averaging reduces the effect of deeply faded REs, which can dominate the uncoded BER. With separate decoding and Gaussian inputs, however, symbol $i$ supports the rate $\log_2(1+\gamma_i)=-\log_2\mathrm{MSE}_i$, which is convex in $\mathrm{MSE}_i$, so the same averaging cannot increase the sum rate,
\begin{equation}
\sum_i\log_2(1+\gamma_i)\leq\sum_\ell\log_2(1+\snrps|\xi_\ell|^2),
\label{eq:rate}
\end{equation}
with equality if and only if $|\xi_\ell|$ is constant over each $\Omega_i$ (see Appendix~\ref{app:div}). OFDM on the same RE grid and with the same prefix attains the right-hand side.

\subsubsection{Sensing: Detection, Estimation, and Dynamic Range}
\label{sec:msense}
The detection probability $\Pd$ is the fraction of frames in which a matched local CFAR peak falls within one unpadded resolution bin per dimension of the true target range and Doppler. The range and velocity root-mean-square errors (RMSEs) are evaluated conditional on detection and compared with the square root of the frame-averaged local Cram\'er--Rao bound (CRB), obtained from observations after prefix removal with nuisance complex amplitude and finite-difference delay and Doppler derivatives using $q(t)$. The dynamic range $\Dmax$ (in dB) is the largest strong-to-weak echo power ratio at which the weak target achieves $\Pd\geq0.5$. When a control experiment with only the strong echo is performed, $\Dmax$ is withheld if the control yields a detection fraction of at least $0.5$ at the location of the weak target.

Neglecting ICI and interblock interference, the MF response of an on-grid reflector is $\hat H_{k,n}=H_{k,n}|X_{k,n}|^2$, where $H_{k,n}$ is the reflector response on sensing grid entry $(k,n)$~\cite{liu2025ofdm_sidelobe}. The resulting data-dependent sidelobes can be characterized through the normalized fourth moment of the sensing grid coefficients. With $\bV$ denoting the unitary map from the data symbols to $X_\ell$, the fourth moment of entry $\ell$ is
\begin{equation}
\E[|X_\ell|^4]=2+(\mu_4-2)\sum_i|V_{\ell i}|^4,
\label{eq:mu4}
\end{equation}
which reduces to $2+(\mu_4-2)/|\Omega|$ for equal-power spreading over $|\Omega|$ bins. Let $\mufour$ denote the effective sensing fourth moment, defined as the average of $\E[|X_\ell|^4]$ over the $n_d$ sensing grid entries. The data-dependent sidelobe level averaged over the range-Doppler map and normalized to the nominal reflector peak is
\begin{equation}
\beta\approx\frac{\mufour-1}{n_d},
\label{eq:floor}
\end{equation}
where the unpadded sensing grid has $n_d$ cells and the approximation holds for large $n_d$ (see Appendix~\ref{app:floor}). For constant-modulus data, OFDM gives $\mufour=1$ and no data-dependent sidelobes. Spreading combines multiple independent symbols, which raises $\mufour$ toward 2 as $\mu_4<2$ for the evaluated constellations. For AFDM, the blockwise sensing spectrum differs from $\tilde\bx$, and $\mufour$ is evaluated by averaging~\eqref{eq:mu4} over the sensing grid.

For MF processing with on-grid echoes separated beyond the detector guard cells, data-dependent sidelobes, Doppler-induced ICI, and uncorrelated hardware distortion are modeled as homogeneous Gaussian interference across the CFAR training cells. The resulting dynamic range is approximated by
\begin{align}
\Dmax\approx{}&10\log_{10}n_d-10\log_{10}\zeta\notag\\
&-10\log_{10}\big(\mufour-1+P_{\mathrm{ICI}}+\mathrm{SDR}^{-1}+\snrps_{\mathrm s}^{-1}\big),
\label{eq:dmax}
\end{align}
where $P_{\mathrm{ICI}}\approx(\pi\varepsilon)^2/3$ is the small-$\varepsilon$ approximation of $1-\operatorname{sinc}^2(\varepsilon)$ for its Doppler-induced ICI power relative to the echo power, and $\varepsilon$ is its Doppler shift normalized to the frequency bin spacing of the processing blocks. 
The corresponding subcarrier spacing is $\Delta f$ for the CP
waveforms and the DFT bin spacing is $f_s/M_{\mathrm b}$ for
the RCP waveforms.
The signal-to-distortion ratio (SDR) is the power of the strong echo relative to the uncorrelated distortion distributed across the sensing map, which comprises the IQ image, LO leakage, and quantization noise. The parameter $\zeta$ is the detection SINR required for $\Pd=0.5$ at the prescribed $\Pfa$ (see Appendix~\ref{app:cfar}).

\subsubsection{Hardware: Peak-to-Average Power Ratio and Total Degradation}
\label{sec:mhw}
The frame peak-to-average power ratio (PAPR) is the ratio of the peak power to the average power within a transmitted frame. Its complementary cumulative distribution function (CCDF) gives the probability that the PAPR exceeds a specified value. The effect of waveform structure on PA operation is evaluated through total degradation (TD), defined in decibels as the sum of OBO and the additional SNR needed to meet a specified BER~\cite{dardari2000td}. The IBO is optimized separately for each waveform to minimize TD. At equal average radiated power, OBO determines the required PA saturation power; at equal PA saturation power, OBO limits the available radiated power.

\subsubsection{ISAC: Range and Spectral Efficiency}
\label{sec:misac}

The maximum ISAC range is defined as the largest distance at which $\Pd\geq0.9$ and $\mathrm{GMI}_1\geq1$\,bit per data symbol with either QPSK or 16-QAM, assuming equal distances to the receiving UAV and the target~\cite{an2023pdrate}. Using the link budget in~\eqref{eq:budget}, the range is evaluated under equal average radiated power and equal PA saturation power. In the latter case, the radiated power of each waveform is reduced by its excess OBO at minimum TD relative to DFT-s-OFDM, assuming negligible residual phase noise. The detection curves at 25\,m are mapped to distance through~\eqref{eq:budget}. For ODDM and AFDM with 35\,dBi antennas, the curves at 76\,m provide conservative range estimates due to the range-dependent loss under blockwise sensing.

The spectral efficiency is given by $\eta=\mathrm{GMI}_1\,n_d/n_f$ in bit/s/Hz, where $\mathrm{GMI}_1$ is the larger of the QPSK and 16-QAM values, accounting for prefix overhead and taking $f_s$ as the reference bandwidth.

\section{NUMERICAL RESULTS}
\label{sec:perf}

In this section, we first provide simulation parameters, then present performance results for communication, sensing, hardware impairments, and ISAC.   

\vspace{-4mm}
\subsection{Evaluation Settings}
\label{sec:setup}

The communication and sensing performances of OFDM, DFT-s-OFDM, TS-OFDM, OTFS, ODDM, and AFDM are evaluated under the system model described in Section~\ref{sec:system}, using the parameters listed in Table~\ref{tab:params}. The subcarrier spacing and frame duration are selected to keep the maximum Doppler shift small relative to the subcarrier spacing and the target displacement within a frame small relative to the range resolution, while the CP accommodates the maximum evaluated path delay. To limit computational cost, communication is evaluated over the reduced bandwidth at the per-sample SNR of the full band, preserving the subcarrier spacing, frame duration, prefix overhead, and physical channel parameters, but with less frequency diversity available. The MFB comparison uses the smaller grid in Table~\ref{tab:params}, with integer delay and Doppler bins and a fixed Rician factor at each operating point. In the phase noise evaluation, the subcarrier spacing is varied at fixed reduced bandwidth and $N$. The PAPR and sensing evaluations use the full bandwidth, except for the range and Doppler cuts, ADC quantization, and dynamic range comparisons at varying subcarrier counts.

\begin{table}[!t]
\caption{Evaluation Parameters}
\label{tab:params}
\centering
\scriptsize
\setlength{\tabcolsep}{3pt}
\begin{tabular}{@{}p{2.55cm}p{1.25cm}p{2.75cm}l@{}}
\toprule
\textbf{Parameter} & \textbf{Symbol} & \textbf{Value} & \textbf{Source}\\
\midrule
\multicolumn{4}{c}{\textbf{Frame and waveforms}}\\
\midrule
Carrier frequency & $f_c$ & $300$\,GHz & \\
Subcarrier spacing & $\Delta f$ & $480$\,kHz & \\
Subcarriers (full / reduced / MFB) & $M$ & $10240$ / $1024$ / $32$ & \\
Sampling rate (full / reduced band) & $f_s$ & $4.9152$\,GHz / $491.52$\,MHz & \\
OFDM symbols per frame (main / MFB) & $N$ & $32$ / $16$ & \\
CP length & $\Lcp$ & $M/4$ & \\
RRC roll-off; PA oversampling factor & & $0.1$; $4$ & \\
AFDM Doppler bins; guard bins; second chirp parameter & $\alpha_{\max}$; $k_\nu$; $c_2$ & $4$; $1$; $1/(2\pi Q)$ & \cite{bemani2023afdm}\\
\midrule
\multicolumn{4}{c}{\textbf{Channel profiles (A / B / C / D)}}\\
\midrule
Rician factor (dB) & $K$ & $17.5$ / $13.1$ / $6.2$ / no LoS & \cite{abbasi2023d2d,li2025dtecm}\\
rms delay spread (ns) & $\tau_{\mathrm{rms}}$ & $5$ / $6.8$ / $22.9$ / $55$ & \cite{abbasi2023d2d,li2025dtecm}\\
Reflected paths & $P$ & $2$ / $2$ / $3$ / $6$--$8$ & \\
Receiving UAV speed (m/s) & $v$ & $0$ / $50$ / $50$ / $50$ & \cite{nr_isac_limits2026}\\
\midrule
\multicolumn{4}{c}{\textbf{Link budget and target}}\\
\midrule
Average transmit power & $P_{\mathrm{avg}}$ & $4$\,dBm & \\
Transmit and receive antenna gain & $G_{\mathrm a}$ & $25$\,dBi / $35$\,dBi & \\
Noise figure & $10\log_{10}F$ & $12$\,dB & \cite{etsi_thz004}\\
Gaseous absorption & $\kappa$ & $5.25$\,dB/km & \cite{itur_p676}\\
Target RCS & $\sigma_{\mathrm{RCS}}$ & $-12.81$\,dBsm & \cite{tr38901}\\
Target range; radial speed & $R_u$; $|v_u|$ & $10$--$78$\,m; up to $50$\,m/s & \cite{nr_isac_limits2026}\\
\midrule
\multicolumn{4}{c}{\textbf{Hardware}}\\
\midrule
PA gain; saturation amplitude; smoothness & $G$; $V_{\mathrm{sat}}$; $p_{\mathrm R}$ & $7.76$; $0.79$; $1.78$ & \cite{etsi_thz004}\\
SSB phase noise plateau up to 1\,MHz (UE) & $\mathcal L(f)$ & $-78.4$\,dBc/Hz & \cite{etsi_thz004}\\
IQ image; LO leakage & & $-20$ to $-40$\,dBc; $-28$\,dBc & \\
ADC resolution; rail loading & & $4,5,6,8$\,bits; $3\times$ per-rail rms & \\
\midrule
\multicolumn{4}{c}{\textbf{Sensing receiver}}\\
\midrule
False alarm probability; interior training cells & $\Pfa$; $N_t$ & $10^{-4}$; $734$ & \\
CFAR training; guard window (range $\times$ Doppler bins) & & $\pm6\times\pm4$; $\pm1.5\times\pm1.5$ & \\
\bottomrule
\multicolumn{4}{@{}p{0.97\columnwidth}@{}}{\vspace{0.5mm}A semicolon separates parameters and a slash marks alternative settings. After zero padding, one resolution bin spans 2 range cells and 4 Doppler cells. The listed training-cell count applies away from delay boundaries.}
\end{tabular}
\vspace{-3mm}
\end{table}

For the link budget in~\eqref{eq:budget}, the noise power is calculated over the full bandwidth with a thermal noise density of $-174$\,dBm/Hz. The nominal target RCS of $-12.81$\,dBsm is adopted from the small UAV mean component of 3GPP Release~19~\cite{tr38901}. With 25\,dBi antennas, the target echo SNR ranges from $-27$ to $-63$\,dB per sample over 10--78\,m, lying far below the communication SNR. Target detection therefore relies on coherent integration across the frame.

\begin{figure*}[t]
\centering
\includegraphics[width=\textwidth]{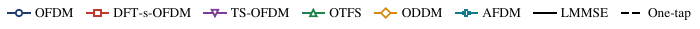}\\[-1pt]
\subfloat[Profile A\label{fig:ber_A}]{\includegraphics[width=0.245\textwidth]{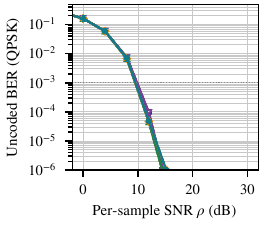}}\hfill
\subfloat[Profile B\label{fig:ber_B}]{\includegraphics[width=0.245\textwidth]{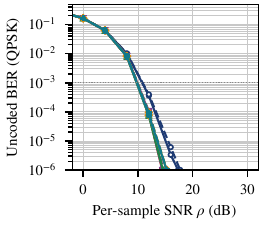}}\hfill
\subfloat[Profile C\label{fig:ber_C}]{\includegraphics[width=0.245\textwidth]{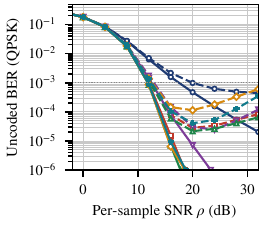}}\hfill
\subfloat[Profile D\label{fig:ber_D}]{\includegraphics[width=0.245\textwidth]{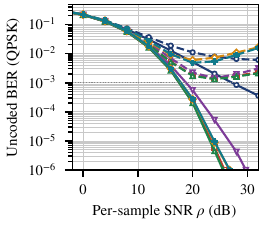}}\\
\subfloat[Canyon, slow\label{fig:ber_slow}]{\includegraphics[width=0.245\textwidth]{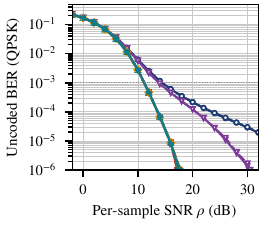}}\hfill
\subfloat[Canyon, fast\label{fig:ber_fast}]{\includegraphics[width=0.245\textwidth]{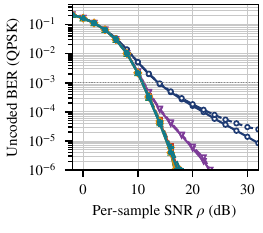}}\hfill
\subfloat[Canyon, dense\label{fig:ber_dense}]{\includegraphics[width=0.245\textwidth]{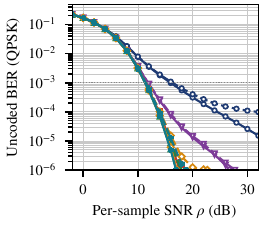}}\hfill
\subfloat[Canyon, blocked LoS\label{fig:ber_blocked}]{\includegraphics[width=0.245\textwidth]{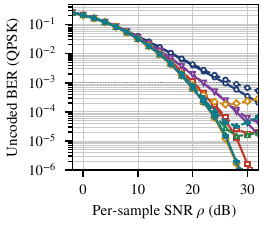}}
\caption{Uncoded QPSK BER of the six waveforms for profiles A--D and the four street canyon cases; the dotted line marks a BER of $10^{-3}$.}
\label{fig:regimes}
\vspace{-4mm}
\end{figure*}

To examine the influence of channel dispersion on waveform performance, four stochastic multipath profiles are considered, ranging from static LoS-dominated conditions (A) to mobile LoS conditions (B), a weaker LoS component (C), and NLoS conditions (D). The Rician factors and rms delay spreads in Table~\ref{tab:params} are adopted from ground-level measurements at 140--320\,GHz~\cite{abbasi2023d2d,li2025dtecm}. These profiles are complemented by the LoS and blocked-LoS street canyon scenarios in Fig.~\ref{fig:scenario}(a)--(b), modeled using the environment-aware GBSM in~\cite{almuallim_gbsm}, in which channel dispersion depends on UAV trajectories, blockage, and antenna directivity. The ISAC UAV hovers 25\,m above the centerline of a 10\,m wide street between 20\,m high buildings, while the receiving UAV flies 5\,m above the ground at a horizontal distance of 10\,m from the ISAC UAV. The four cases in Table~\ref{tab:canyon} comprise three LoS flights with isotropic antennas, differing in speed and number of reflecting surfaces, and a fast flight with 25\,dBi antennas and blocked LoS. Although the LoS cases have Rician factors within the range of profiles A--C and the blocked case has no LoS path, as in profile D, the street canyon cases exhibit smaller delay and Doppler spreads than profiles C and D.

\begin{table}[!t]
\caption{Street Canyon Cases~\cite{almuallim_gbsm}}
\label{tab:canyon}
\centering
\scriptsize
\begin{tabular*}{\columnwidth}{@{}l@{\extracolsep{\fill}}cccccc@{}}
\toprule
Case & $v$ (m/s) & Surfaces & Antennas & $K$ (dB) & $\tau_{\mathrm{rms}}$ (ns) & $\nu_{\mathrm{rms}}$ (kHz)\\
\midrule
Slow & 5 & 3 & isotropic & 11.7 & 4.3 & 0.7\\
Fast & 30 & 3 & isotropic & 13.1 & 4.5 & 4.1\\
Dense & 30 & 5 & isotropic & 10.6 & 5.5 & 5.0\\
Blocked & 30 & 3 & 25\,dBi & no LoS & 3.1 & 4.4\\
\bottomrule
\end{tabular*}
\par\vspace{0.5mm}
\parbox{\columnwidth}{$v$: speed of the receiving UAV, with the ISAC UAV hovering. Surfaces: number of reflecting surfaces on each wall and on the ground. $K$, $\tau_{\mathrm{rms}}$, $\nu_{\mathrm{rms}}$: median Rician factor and average rms delay and Doppler spreads.}
\vspace{-3mm}
\end{table}

Fractional delays are approximated using a finite-support Hann-windowed sinc kernel to preserve channel matrix sparsity, except in the isolated target sensing evaluation, where the exact raised-cosine response $q(t)$ is used. Common channel, noise, and target phase realizations are shared across waveforms while ODDM and AFDM use a subset of the CP waveform channel realizations in the stochastic profiles. Adaptive stopping based on error counts and, where applicable, estimation accuracy is employed in the BER evaluations, while fixed realization counts are used for the other performance metrics.

\vspace{-4mm}
\subsection{Communication Performance}
\label{sec:comm}

Fig.~\ref{fig:regimes} compares the uncoded QPSK BER across profiles A--D and the four street canyon cases. At a BER of $10^{-3}$ with full LMMSE equalization, the gain of the precoded waveforms over OFDM grows from at most 0.4\,dB in the LoS-dominated profile A to 8.4--9.7\,dB in the NLoS profile D. Spreading across frequency exploits delay dispersion, whereas spreading across time provides gains when the channel varies appreciably over a frame. This distinction is particularly evident in the street canyon: in the slow flight, TS-OFDM, which spreads only across time, gains 0.6\,dB over OFDM, whereas the other four waveforms that spread across frequency gain 3.3\,dB over OFDM. The larger Doppler spreads of the fast and dense flights bring the gain of TS-OFDM close to that of these waveforms, while OTFS, ODDM, and AFDM yield the largest gains of 6.6--6.7\,dB when LoS is blocked. Under the diagonal channel assumptions of~\eqref{eq:hm}, the harmonic mean relation explains how spreading mitigates the effect of deeply faded REs. If a fraction of the REs in $\Omega_i$ experiences a complete fade, $1+\gamma_i$ is bounded by the inverse of that fraction, whereas an OFDM symbol on a completely faded RE has zero SINR.

\begin{figure*}[!t]
    \centering
    \begin{minipage}[t]{\columnwidth}
        \centering
        \includegraphics[width=\columnwidth]{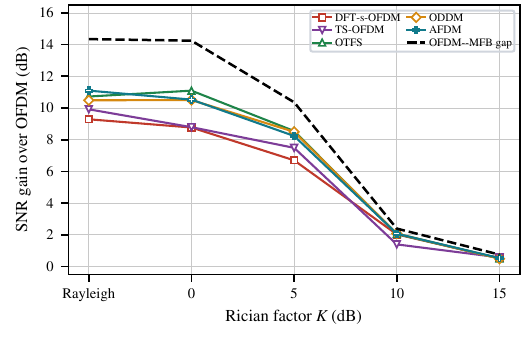}
        \caption{SNR gain over OFDM at a QPSK BER of $10^{-3}$ for varying Rician factor, together with the gap between OFDM and the MFB.}
        \label{fig:headroom}
    \end{minipage}
    \hfill
    \begin{minipage}[t]{\columnwidth}        
        \centering
        \includegraphics[width=\columnwidth]{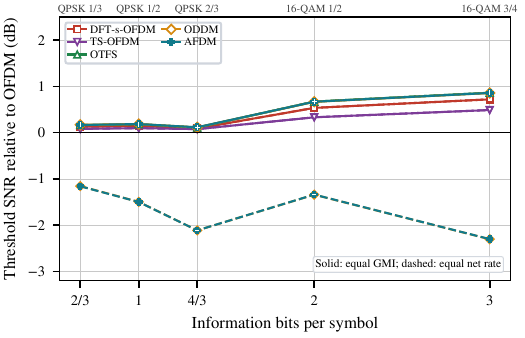}
        \caption{SNR relative to OFDM at the GMI and net rate thresholds for varying information bits per symbol in the street canyon with blocked LoS. The two thresholds coincide for the CP waveforms.}
        \label{fig:reversal}
    \end{minipage}
    \vspace{-4mm}
\end{figure*}

\begin{figure*}[!t]
\centering
\subfloat[Range]{\includegraphics[width=\columnwidth]{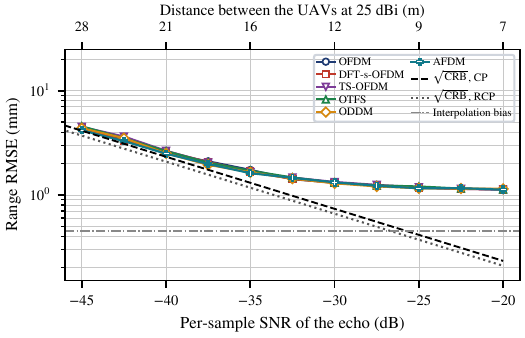}}
\hfil
\subfloat[Velocity]{\includegraphics[width=\columnwidth]{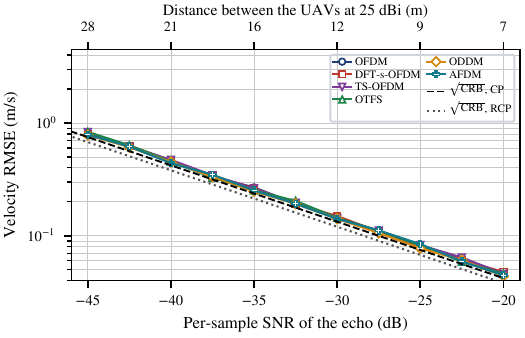}}
\caption{Range and velocity RMSEs of an isolated target versus per-sample echo SNR, together with the square root of the frame-averaged CRB and, in (a), the estimated bias of parabolic interpolation. The upper axes show the corresponding target ranges for 25\,dBi antenna gains.}
\label{fig:rmse}
\vspace{-4mm}
\end{figure*}


The gains observed with full LMMSE equalization depend on how effectively the receiver compensates for channel dispersion. As shown by the dashed and solid curves in Fig.~\ref{fig:regimes}, the penalty of one-tap equalization is negligible in the LoS-dominated profiles A and B but increases with channel variation, with OFDM exhibiting the largest penalty in profile C at a BER of $10^{-3}$. In profiles C and D, the BER curves of OFDM with one-tap equalization flatten substantially at high SNR, whereas those of the precoded waveforms turn upward. As the equalizer coefficients approach those of channel inversion, the residual Doppler-induced ICI on faded REs is amplified and distributed by inverse precoding among the data symbols occupying these REs. The highest BER at high SNR in profile D is observed for ODDM and AFDM, for which overlap-save processing without per-symbol CPs imposes additional limitations.

For examining the limits of the gains from spreading, Fig.~\ref{fig:headroom} compares the SNR gains over OFDM with the gap between OFDM and the MFB for varying Rician factor. The gap is largest at $K=0$\,dB among the evaluated Rician factors and decreases as the LoS component becomes dominant, consistent with the small BER differences observed in profiles A and B. The gains of all precoded waveforms remain within this gap, although for ODDM and AFDM, the OFDM MFB serves as a reference rather than a strict bound due to the different prefix structures.

Fig.~\ref{fig:reversal} depicts threshold SNR relative to OFDM for the other five waveforms under varying information bits per symbol. Despite the gains in uncoded BER, OFDM requires the lowest SNR at each evaluated GMI threshold in the street canyon with blocked LoS, consistent with the Gaussian-input result in~\eqref{eq:rate}. The same ordering is observed in the other street canyon cases and in profile D. Accounting for prefix overhead, however, changes the relative performance at equal net rate. Within the same frame duration, ODDM and AFDM carry approximately 24\% more data symbols than the CP waveforms, lowering the required GMI per data symbol. In all four street canyon cases, the reduced prefix outweighs the GMI penalty associated with spreading, yielding an SNR advantage of 1.2--2.3\,dB at equal net rate across the five evaluated MCSs (QPSK 1/3, 1/2, 2/3; 16-QAM 1/2, 3/4), with the largest advantage at 16-QAM with code rate 3/4. The net rate advantage of ODDM and AFDM thus arises primarily from reduced prefix overhead rather than spreading.



\begin{figure*}[!t]
\centering
\subfloat[Range cut]{\includegraphics[width=\columnwidth]{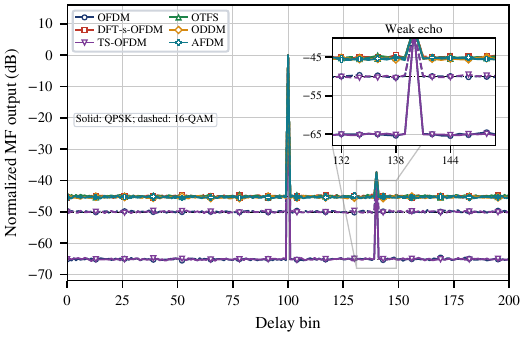}\label{fig:cutrange}}
\hfil
\subfloat[Doppler cut]{\includegraphics[width=\columnwidth]{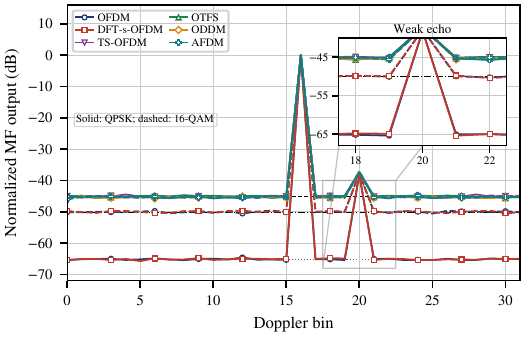}\label{fig:cutdoppler}}
\caption{Range and Doppler cuts of the MF map through a strong static echo at 20\,dB per sample, with a weak echo 38\,dB below it. Dotted lines indicate $\beta$ from~\eqref{eq:floor} for the CP waveforms and the noise level.}
\label{fig:cut_range_doppler}
\end{figure*}

\vspace{-4mm}
\subsection{Sensing Performance}
\label{sec:sense}

\begin{figure*}[!t]
    \centering
    \begin{minipage}[t]{\columnwidth}
        \centering
        \includegraphics[width=\columnwidth]{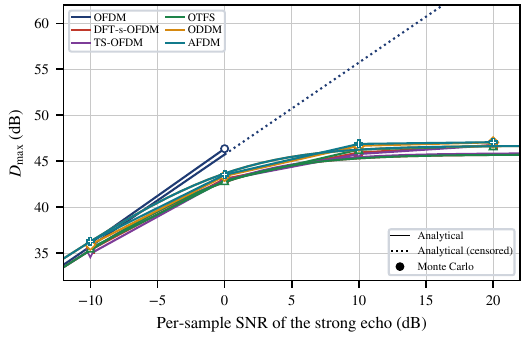}
        \caption{Dynamic range versus per-sample SNR of the strong echo, with the weak target on the same Doppler row. Analytical results from~\eqref{eq:dmax} (lines) and Monte Carlo results (markers). Dotted lines indicate QPSK cases without Monte Carlo estimates.}
        \label{fig:dmax}
    \end{minipage}
    \hfill
    \begin{minipage}[t]{\columnwidth}        
        \centering
        \includegraphics[width=\columnwidth]{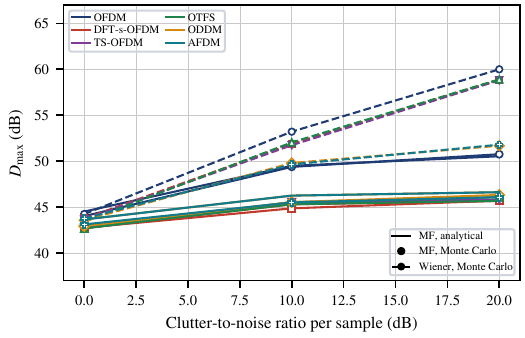}
        \caption{Dynamic range versus per-sample clutter-to-noise ratio for 16-QAM with MF and Wiener filtering. MF analytical results from~\eqref{eq:dmax} and Monte Carlo estimates; the arrow indicates a lower bound.}
        \label{fig:clutter}
    \end{minipage}
    \vspace{-4mm}
\end{figure*}

Fig.~\ref{fig:rmse} shows range and velocity RMSEs for an isolated target for varying per-sample echo SNR. For an isolated target at 25\,m, the six waveforms achieve similar detection and estimation performance. Their SNR thresholds for $\Pd=0.5$ lie within 0.5\,dB, and across the points with $\Pd\geq0.5$, their range and velocity RMSEs differ by at most 13\%. At these low echo SNRs, receiver noise dominates the data-dependent sidelobes, and the Wiener filter approaches a scaled MF~\cite{du2026wiener}. At longer ranges, however, the prefix structure affects detection performance under the adopted sensing processing. For ODDM and AFDM, the blockwise sensing reference omits delayed contributions from the preceding processing block. Increasing the target range from 25 to 76 m introduces an additional peak-power loss of approximately 1.3 dB for ODDM and AFDM, whereas that of OFDM remains unchanged.

In the presence of the strong echo, data-dependent sidelobes can mask weaker targets, revealing differences among the waveforms. The distribution of these sidelobes across the range-Doppler map depends on the spreading structure. Fig.~\ref{fig:cut_range_doppler} depicts range and Doppler cuts of the MF map for a strong static echo at 20 dB per sample. TS-OFDM exhibits the same sidelobe statistics as OFDM on the range cut, whereas DFT-s-OFDM does so on the Doppler cut (see Appendix~\ref{app:floor}). With constant-modulus QPSK, the data-dependent sidelobes on the corresponding cuts vanish, leaving receiver noise dominant. For ODDM and AFDM, the sidelobe levels lie about 0.8\,dB above the prediction of~\eqref{eq:floor}, close to those of the precoded CP waveforms, due to the delayed contributions omitted by the blockwise sensing reference.


Fig.~\ref{fig:dmax} illustrates the transition from noise-limited to sidelobe-limited detection as the SNR of the strong echo increases. Without receiver distortion, the approximation in~\eqref{eq:dmax} agrees within 2.3\,dB with the Monte Carlo estimates across subcarrier counts, modulation orders, and strong echo velocities, confirming the role of the fourth moment in~\eqref{eq:mu4}. With QPSK, OFDM already exhibits a dynamic range advantage of approximately 3\,dB over the precoded waveforms at a strong-echo SNR of 0\,dB per sample.


\begin{figure*}[!t]
    \centering
    \begin{minipage}[t]{\columnwidth}
        \centering
        \includegraphics[width=\columnwidth]{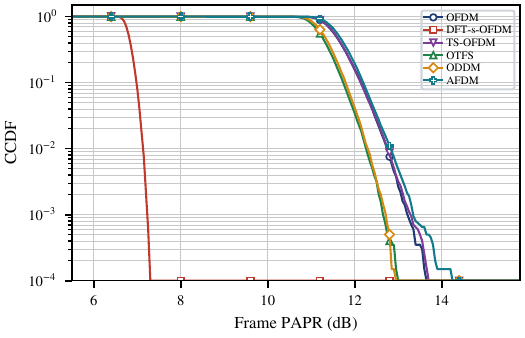}
        \caption{CCDF of the frame PAPR after RRC shaping for QPSK.}
        \label{fig:papr}
    \end{minipage}
    \hfill
    \begin{minipage}[t]{\columnwidth}        
        \centering
        \includegraphics[width=\columnwidth]{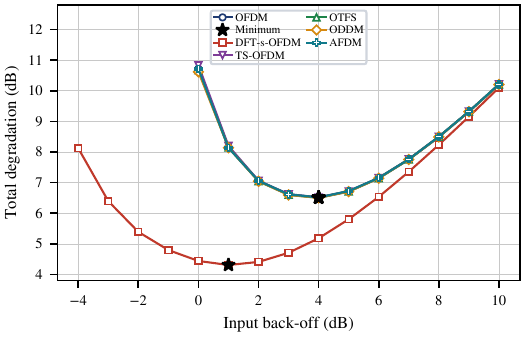}
        \caption{Total degradation versus IBO for 16-QAM at $10^{-2}$ BER.} 
        \label{fig:td}
    \end{minipage}
    \vspace{-2mm}
\end{figure*}

\begin{figure*}[!t]
    \centering
    \begin{minipage}[t]{\columnwidth}
        \centering
        \includegraphics[width=\columnwidth]{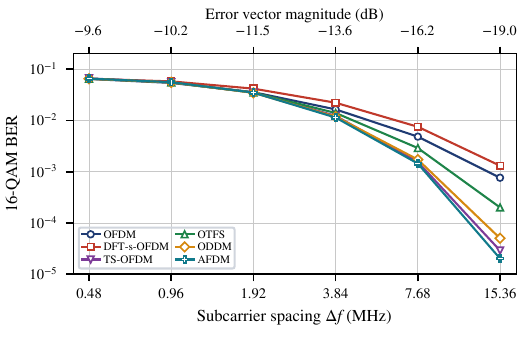}
        \caption{16-QAM BER with CPE correction versus subcarrier spacing at a per-sample SNR of 32\,dB under UE-class oscillators. The upper axis indicates the average EVM across the six waveforms.}
        \label{fig:pn}
    \end{minipage}
    \hfill
    \begin{minipage}[t]{\columnwidth}        
        \centering
        \includegraphics[width=\columnwidth]{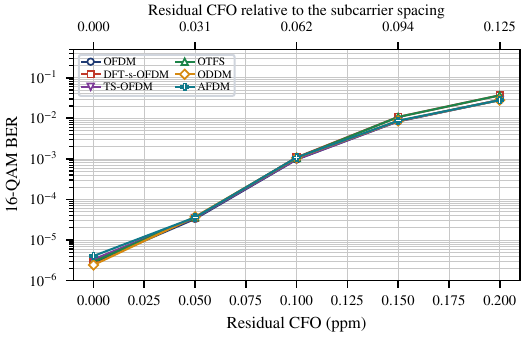}
        \caption{16-QAM BER with CPE correction versus residual CFO at a per-sample SNR of 20\,dB without phase noise.}
        \label{fig:cfo}
    \end{minipage}
    \vspace{-4mm}
\end{figure*}

The same distinction between noise-limited and sidelobe-limited detection applies in static clutter, where a strong reflector within the beam can limit detection even outside its range and Doppler cuts. Fig.~\ref{fig:clutter} provides dynamic range for varying clutter-to-noise ratio for 16-QAM. As seen in the figure, with MF processing, OFDM achieves a dynamic range advantage of 4.4--5.1\,dB at a clutter-to-noise ratio of 20\,dB per sample, and the derived~\eqref{eq:dmax} remains accurate within 1\,dB. Wiener filtering increases the dynamic range of the precoded CP waveforms to approximately 59\,dB, compared with 52\,dB for ODDM and AFDM, consistent with the residual interblock interference that scalar Wiener filtering cannot fully suppress.


\vspace{-5mm}
\subsection{Performance Under Hardware Impairments}
\label{sec:hw}



Fig.~\ref{fig:papr} shows CCDF for varying frame PAPR where a considerably lower PAPR for DFT-s-OFDM than for the other five waveforms, with 7.2\,dB compared with 12.6--13.3\,dB at a CCDF of $10^{-3}$. This difference can be explained through the fourth moment relation in~\eqref{eq:mu4} by replacing $\bV$ with $\bP$ to characterize the time domain samples before pulse shaping. With full subcarrier allocation, DFT-s-OFDM preserves the fourth moment $\mu_4$ of the data symbols in the time domain, whereas OFDM preserves it on the sensing grid. The same mathematical relationship thus explains the respective advantages of DFT-s-OFDM in PAPR and OFDM in sensing dynamic range. 

Fig.~\ref{fig:td} illustrates total degradation for varying IBO for 16-QAM at a BER of $10^{-2}$. As shown in the figure, DFT-s-OFDM achieves a minimum TD of 4.3\,dB, providing a 2.2\,dB advantage that can be translated into additional radiated power at equal PA saturation power. Since there is a common SNR penalty of 1.4\,dB due to amplifier distortion, the lower PAPR allows DFT-s-OFDM to operate at an OBO of 2.9\,dB, compared with 5.1\,dB for the other waveforms at the minimum TD in AWGN.



Fig.~\ref{fig:pn} shows the effect of increasing the subcarrier spacing on the BER under phase noise in the absence of multipath. At 480\,kHz and a per-sample SNR of 32\,dB, the observed BERs of the six waveforms lie between $6.5\times10^{-2}$ and $6.6\times10^{-2}$. Increasing the subcarrier spacing shortens the CPE blocks and reduces the EVM, with differences across waveforms within 0.16\,dB. Despite the comparable EVM, substantial differences in BER emerge, ranging from $1.3\times10^{-3}$ for DFT-s-OFDM to $2\times10^{-5}$ for AFDM at 15.36\,MHz. The localization of data symbols that favors DFT-s-OFDM in amplifier operation becomes a disadvantage under residual phase noise. Each DFT-s-OFDM symbol experiences the phase error of a single sample, whereas OFDM combines samples within one block, OTFS combines samples at the same position across blocks, and ODDM combines samples at different positions within the CPE blocks. TS-OFDM and AFDM spread each symbol across the entire frame. At 15.36\,MHz, the error kurtosis decreases from 4.2 for DFT-s-OFDM to the complex Gaussian value of 2.0 for TS-OFDM and AFDM. Hence, reducing the residual phase error reveals differences in the error distributions that are not captured by the EVM alone.


The BER in Fig.~\ref{fig:cfo} increases similarly for all six waveforms with residual CFO. At 0.2\,ppm, corresponding to 12.5\% of the nominal subcarrier spacing, the BER increases by approximately four orders of magnitude. As with phase noise, CPE correction cannot compensate for phase variations within a block. By contrast, a residual SFO of 1\,ppm raises the BER only to approximately $10^{-5}$ under the evaluated conditions. It is to be noted that the effect of phase noise is less pronounced in sensing due to the shared LO of the ISAC UAV.


\vspace{-4mm}
\subsection{ISAC Performance}
\label{sec:isac}

For all considered waveforms in profile D, Table~\ref{tab:range} lists maximum ISAC range values, which are limited by target detection. At equal average radiated power ($P_{\mathrm{avg}}$), the six waveforms reach 24--25\,m with 25\,dBi antennas. For the four CP waveforms, increasing the antenna gain to 35\,dBi extends this range to 76\,m, where the per-sample echo SNR remains just above the simulated detection threshold of approximately $-42.8$\,dB for $P_{\mathrm{d}}=0.9$. For ODDM and AFDM, the loss from blockwise sensing reduces this range to 73\,m. The lower OBO of DFT-s-OFDM becomes advantageous when the PA saturation power is constrained. At equal PA saturation power ($P_{\mathrm{sat}}$), DFT-s-OFDM benefits from 2.2\,dB higher radiated power and retains an ISAC range of 76\,m with 35\,dBi antennas, compared with 67\,m for the other CP waveforms and 64\,m for ODDM and AFDM. This extension follows from the approximate fourth-root dependence of the noise-limited sensing range on radiated power in~\eqref{eq:budget} when gaseous absorption is neglected.

\begin{figure}[!t]
\centering
\includegraphics[width=\columnwidth]{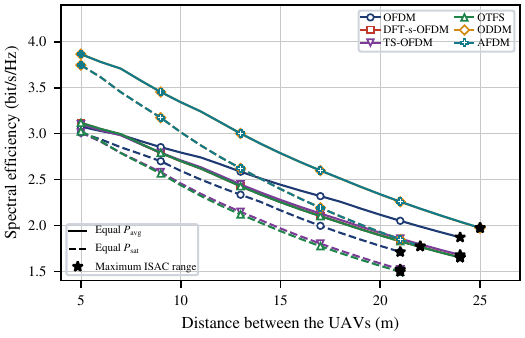}
\caption{Spectral efficiency within the ISAC range versus distance between the UAVs for profile D with 25\,dBi antennas. } 
\label{fig:isac}
\vspace{-4mm}
\end{figure}

Unlike the maximum ISAC range, the spectral efficiency within that range is sensitive to communication channel dispersion. Fig.~\ref{fig:isac} shows the spectral efficiency $\eta$ within the ISAC range of each waveform in the NLoS profile D. At equal average radiated power ($P_{\mathrm{avg}}$), OFDM achieves 11--13\% higher spectral efficiency than the other CP waveforms at 24\,m. Although ODDM and AFDM accommodate approximately 24\% more data symbols per frame, their lower GMI limits the spectral efficiency gain over OFDM to about 9\%. In contrast, in the LoS-dominated profile A, the GMI per data symbol differs by less than 0.5\% across the six waveforms within the ISAC range, and the spectral efficiency gain of ODDM and AFDM is attributed almost entirely to their reduced prefix overhead.

Under equal PA saturation power, the additional radiated power of DFT-s-OFDM outweighs the GMI advantage of OFDM, yielding both a longer ISAC range and higher spectral efficiency than the other CP waveforms over their common operating distances. ODDM and AFDM retain the highest spectral efficiency at shorter distances, but their advantage over DFT-s-OFDM vanishes toward their maximum ISAC range, where the higher radiated power enabled by reduced amplifier back-off compensates for the greater prefix overhead.

\begin{table}[!t]
\caption{Maximum ISAC Range in meters}
\label{tab:range}
\centering
\footnotesize
\setlength{\tabcolsep}{15pt}
\begin{tabular}{@{}lcccc@{}}
\toprule
& \multicolumn{2}{c}{\textbf{25\,dBi}} & \multicolumn{2}{c}{\textbf{35\,dBi}}\\
\cmidrule(lr){2-3}\cmidrule(lr){4-5}
\textbf{Waveform} & $P_{\mathrm{avg}}$ & $P_{\mathrm{sat}}$ & $P_{\mathrm{avg}}$ & $P_{\mathrm{sat}}$\\
\midrule
OFDM & 25 & 22 & 76 & 67\\
DFT-s-OFDM & 24 & 24 & 76 & 76\\
TS-OFDM & 24 & 22 & 76 & 67\\
OTFS & 24 & 22 & 76 & 67\\
ODDM & 25 & 22 & 73 & 64\\
AFDM & 25 & 22 & 73 & 64\\
\bottomrule
\end{tabular}
\vspace{-2mm}
\end{table}

\section{WAVEFORM SELECTION GUIDELINES}
\label{sec:disc}

Evaluating OFDM, DFT-s-OFDM, TS-OFDM, OTFS, ODDM, and AFDM across diverse channels under a unified transceiver framework, we show how these differences shape the reported advantages. In communication, the uncoded BER gain of spreading depends on channel dispersion rather than mobility alone and is the largest without a dominant path, yet spreading gives no per-symbol rate advantage over OFDM. In sensing, OFDM's sensing-grid localization minimizes data-dependent sidelobes, whereas single-prefix RCP waveforms lose peak power with echo delay. In hardware, the amplifier advantage of DFT-s-OFDM extends from communication to sensing-limited ISAC range at equal PA saturation power, while at wide subcarrier spacings phase noise produces markedly different BER despite comparable EVM. 


\begin{table*}[!th]
\caption{Waveform Selection Guidelines for THz UAV ISAC}
\label{tab:select}
\centering
\footnotesize
\setlength{\tabcolsep}{4pt}
\renewcommand{\arraystretch}{1.12}
\begin{tabular}{@{}
>{\raggedright\arraybackslash}p{0.22\textwidth}
>{\raggedright\arraybackslash}p{0.20\textwidth}
>{\raggedright\arraybackslash}p{\dimexpr0.58\textwidth-4\tabcolsep\relax}
@{}}
\toprule
\textbf{Design Priority or Condition} &
\textbf{Favored Waveforms} &
\textbf{Rationale}\\
\midrule

\multicolumn{3}{@{}l}{\textbf{1. Communication and Sensing Requirements}}\\

High per-symbol communication rate
& \textbf{OFDM}
& Subcarrier-wise symbol mapping avoids spreading-induced SINR
averaging, favoring per-symbol GMI in dispersive channels
under LMMSE equalization.\\
\addlinespace[2pt]

High net spectral efficiency at equal average radiated power
& \textbf{ODDM, AFDM}
& Reduced prefix overhead offsets the per-symbol GMI penalty
of spreading, favoring net spectral efficiency.\\
\addlinespace[2pt]

Weak-target detection near strong echoes
& \textbf{OFDM}
& Symbol localization on the sensing grid minimizes average
data-dependent MF sidelobes, favoring sensing dynamic range.\\
\addlinespace[2pt]

Long-delay target sensing
& \textbf{OFDM, DFT-s-OFDM, TS-OFDM, OTFS}
& Per-symbol CPs prevent interblock interference for echo delays
within the CP, avoiding range-dependent peak-power loss
under blockwise sensing.\\

\midrule
\multicolumn{3}{@{}l}{\textbf{2. Channel Conditions}}\\

Dominant LoS propagation path
& \textbf{All six waveforms}
& Comparable per-symbol GMI shifts the selection criteria
toward prefix overhead, sensing dynamic range,
and hardware constraints.\\
\addlinespace[2pt]

Predominantly frequency-selective channels
& \textbf{DFT-s-OFDM, OTFS, ODDM, AFDM}
& Frequency-domain spreading exploits delay diversity,
lowering uncoded BER under full LMMSE equalization.\\
\addlinespace[2pt]

Predominantly time-selective channels
& \textbf{TS-OFDM, OTFS, ODDM, AFDM}
& Time-domain spreading exploits Doppler-induced channel
variations, lowering uncoded BER under full LMMSE
equalization.\\
\addlinespace[2pt]

Doubly selective channels
& \textbf{OTFS, ODDM, AFDM}
& Delay-Doppler and chirp-based spreading exploit both
delay and Doppler diversity, favoring uncoded BER
under full LMMSE equalization.\\

\midrule
\multicolumn{3}{@{}l}{\textbf{3. Hardware Resources and Constraints}}\\

PA-limited ISAC range
& \textbf{DFT-s-OFDM}
& Time-domain symbol localization reduces PAPR and required
back-off, extending the sensing-limited ISAC range
at equal PA saturation power.\\
\addlinespace[2pt]

Low-complexity equalization
& \textbf{OFDM}
& Per-symbol CPs and subcarrier-wise symbol mapping enable
one-tap equalization without despreading or overlap-save
processing under negligible ICI.\\
\addlinespace[2pt]

Residual phase-noise resilience at wide subcarrier spacings
& \textbf{AFDM, TS-OFDM, ODDM}
& Time-domain symbol spreading yields more Gaussian-like
error statistics, lowering uncoded BER despite
comparable EVM.\\

\bottomrule
\end{tabular}
\vspace{-3mm}
\end{table*}

Table~\ref{tab:select} provides the waveform selection guidelines for THz UAV ISAC systems. Symbol localization and prefix structure create competing demands across subsystems, so we organize waveform selection by the binding constraints of the THz UAV deployment. Communication and sensing requirements come first: OFDM favors per-symbol rate in dispersive channels and weak-target dynamic range near strong echoes, ODDM and AFDM favor net spectral efficiency at equal average radiated power, and the CP waveforms favor long-delay sensing. Channel conditions follow: with a dominant LoS path, the six waveforms perform comparably per symbol, so prefix overhead, sensing, and hardware requirements decide the preference; without one, the dominant type of dispersion (frequency-, time-, or doubly selective) determines which spreading waveforms improve uncoded detection. Hardware resources then narrow the choice: DFT-s-OFDM for PA-limited range, OFDM for low-complexity equalization, and AFDM, TS-OFDM, or ODDM for phase-noise robustness at wide subcarrier spacings. 

\vspace{-2mm}
\section{CONCLUSION}
\label{sec:concl}

In this paper, we have compared OFDM, DFT-s-OFDM, TS-OFDM, OTFS, ODDM, and AFDM for THz-band UAV-to-UAV ISAC across different channel conditions under a unified transceiver framework. Our results show that when the LoS path dominates, all six waveforms achieve nearly the same rate per data symbol. We have also developed the analytical approximation for THz UAV sensing performance to link waveform sample statistics, Doppler interference, and receiver distortion to the matched-filter dynamic range. Furthermore, based on the comprehensive performance results, we have come up with waveform selection guidelines for THz UAV ISAC systems depending on communication and sensing performance requirements, different channel conditions, and hardware resources and constraints.

In dispersive channels without a dominant path, DFT-s-OFDM, TS-OFDM, OTFS, ODDM, and AFDM achieve lower uncoded BER values through data-symbol spreading, yet OFDM achieves the highest rate per data symbol under LMMSE equalization. ODDM and AFDM achieve higher net rates than the CP waveforms by using a single prefix per frame, at the expense of more complex equalization and a range-dependent loss in sensing peak power. 
In the presence of strong echoes, OFDM provides the widest matched-filter dynamic range for weak-target detection, as our analytical formulation shows that localizing data symbols on the sensing grid minimizes data-dependent sidelobes. At the transmitter, DFT-s-OFDM achieves the lowest total degradation under amplifier back-off, but is more sensitive than the other waveforms to residual phase noise at wider subcarrier spacings, with both effects stemming from localizing data symbols in the time domain. Symbol localization thus governs the trade-offs among sensing dynamic range, amplifier efficiency, and phase-noise robustness.

For a single target without strong competing echoes, all six waveforms reach nearly the same maximum ISAC range at equal average radiated power under noise-limited detection. Under amplifier back-off at equal PA saturation power, DFT-s-OFDM achieves the longest ISAC range because its lower PAPR permits higher radiated power. Since no single waveform leads across all evaluated criteria, waveform selection for THz UAV ISAC systems should be guided by communication and sensing requirements, channel conditions, and transceiver hardware resources. Future work should examine how practical channel and phase estimation, iterative detection, multi-antenna processing, and waveform-adaptive sensing receivers affect these trade-offs.

\vspace{-4mm}

\appendices

\section{SINR and Rate Under Equal-Power Spreading}
\label{app:div}

For the diagonalizable channel model, $\tilde\bH_{\mathrm c}=\bF^H\bm\Xi\bF$, where $\bm\Xi=\diag(\bm\xi)$ and $\bF=\bI_N\otimes\bF_M$ for CP waveforms or $\bF=\bF_{n_d}$ for ODDM and AFDM. Defining the unitary matrix $\bW=\bF\bP$, the LMMSE error covariance for unit-power symbols is
\begin{equation*}
\bm E=\sigma^2\bW^H(\bm\Xi^H\bm\Xi+\sigma^2\bI)^{-1}\bW.
\end{equation*}
Under equal-power spreading, $|W_{\ell i}|^2=1/|\Omega|$ for $\ell\in\Omega_i$ and zero otherwise. Hence,
\begin{equation*}
\mathrm{MSE}_i=\frac{1}{|\Omega|}
\sum_{\ell\in\Omega_i}(1+\snrps|\xi_\ell|^2)^{-1},
\end{equation*}
where $\snrps=1/\sigma^2$, and $\gamma_i=1/\mathrm{MSE}_i-1$ yields~\eqref{eq:hm}. For ODDM and AFDM, $|\Omega|=M_o$ and $n_d$, respectively.

The harmonic--geometric mean inequality gives
\begin{equation*}
\log_2(1+\gamma_i)\leq
\frac{1}{|\Omega|}
\sum_{\ell\in\Omega_i}\log_2(1+\snrps|\xi_\ell|^2),
\end{equation*}
with equality if and only if $|\xi_\ell|$ is constant over $\Omega_i$. By unitarity, each spectral component belongs to exactly $|\Omega|$ sets $\Omega_i$. Summing over $i$ yields~\eqref{eq:rate}, whose upper bound equals the joint Gaussian-input mutual information
$\log_2\det(\bI+\snrps\bW^H\bm\Xi^H\bm\Xi\bW)$.

\section{Data-Dependent Sidelobes and Principal Cuts}
\label{app:floor}

For $X_\ell=\sum_iV_{\ell i}d_i$, with unitary $\bV$ and independent, zero-mean, proper, unit-power symbols,
\begin{equation*}
\E[|X_\ell|^4]
=2+(\mu_4-2)\sum_i|V_{\ell i}|^4,
\end{equation*}
where $\mu_4=\E[|d_i|^4]$. Equal-power spreading gives $\sum_i|V_{\ell i}|^4=1/|\Omega|$, yielding~\eqref{eq:mu4}. By Parseval's relation, the total fluctuation energy over the range--Doppler grid is $n_d\sum_\ell\mathrm{Var}(|X_\ell|^2)$. Subtracting the zero-lag variance $n_d(\mu_4-1)$, which follows from energy preservation, and normalizing by $n_d^2(n_d-1)$ yields~\eqref{eq:floor} for large $n_d$~\cite{liu2025ofdm_sidelobe,du2026wiener}.

For an on-grid target at $(l_0,m_0)$, without ICI or inter-block interference, the range and Doppler cuts through the peak depend on the marginal energies $\sum_n|X_{k,n}|^2$ and $\sum_k|X_{k,n}|^2$, respectively. By Parseval's relation, TS-OFDM preserves the former and DFT-s-OFDM the latter, reproducing the corresponding OFDM cuts. Both invariances are preserved under DFT zero padding. Neither invariance generally holds for ODDM and AFDM, whose data symbols spread across both axes of their blockwise sensing grids.

\section{CFAR Threshold and Dynamic Range}
\label{app:cfar}

For $N_t$ independent exponential training cells, cell-averaging CFAR uses the threshold factor $T_{\mathrm{th}}=N_t(\Pfa^{-1/N_t}-1)$. Under Gaussian interference and noise, with independent training and test cells, a non-fluctuating target with peak SINR $\zeta$ has detection probability
\begin{equation}
\Pd(\zeta)=\E_Z\big[
Q_1\big(\sqrt{2\zeta},\sqrt{2T_{\mathrm{th}}Z}\big)
\big],
\label{eq:zeta}
\end{equation}
where $Z\sim\Gamma(N_t,1/N_t)$ is the normalized training-cell mean, with shape $N_t$ and scale $1/N_t$, and $Q_1$ is the first-order Marcum $Q$-function. For Table~\ref{tab:params}, the required SINRs for $\Pd=0.5$ and $0.9$ are 9.43 and 11.78\,dB, respectively. The specified $\Pfa$ is nominal due to zero-padding-induced correlation.

Under the homogeneous-interference approximation and neglecting weak-target self-noise, the peak SINR of a target $D$\,dB below a strong echo is
\begin{equation*}
\zeta=
\frac{10^{-D/10}n_d\rho_{\mathrm s}}
{(\mufour-1+P_{\mathrm{ICI}}+\mathrm{SDR}^{-1})
\rho_{\mathrm s}+1}.
\end{equation*}
Equating its resulting peak SINR to $\zeta$ and solving for $D=\Dmax$ yields~\eqref{eq:dmax}, with $\mufour$ replaced by $\mu_4$ when the CFAR training cells lie along the range cut for TS-OFDM or the Doppler cut for DFT-s-OFDM.

\bibliographystyle{IEEEtran} 
\bibliography{References}

@misc{itur_p676,
  author       = {{ITU-R}},
  title        = {{Attenuation by atmospheric gases and related effects}},
  howpublished = {Recommendation ITU-R P.676-13, Geneva, Switzerland},
  month        = aug,
  year         = {2022}
}

@misc{ts38211,
  author       = {{3GPP}},
  title        = {{NR; Physical channels and modulation}},
  howpublished = {3GPP TS 38.211, V19.5.0},
  month        = sep,
  year         = {2026}
}

@misc{ts38212,
  author       = {{3GPP}},
  title        = {{NR; Multiplexing and channel coding}},
  howpublished = {3GPP TS 38.212, V19.4.0},
  month        = jun,
  year         = {2026}
}

@misc{tr38901,
  author       = {{3GPP}},
  title        = {{Study on channel model for frequencies from 0.5 to 100 GHz}},
  howpublished = {3GPP TR 38.901, V19.5.0},
  month        = sep,
  year         = {2026},
  note         = {Clause 7.9}
}

@misc{ran1_122_report,
  author       = {{3GPP TSG RAN WG1}},
  title        = {{Final minutes report of RAN1\#122}},
  howpublished = {Bengaluru, India, Aug. 25--29},
  year         = {2025},
  url          = {https://www.3gpp.org/ftp/tsg_ran/WG1_RL1/TSGR1_122/Report/}
}

@misc{etsi_thz004,
  author       = {{ETSI}},
  title        = {{TeraHertz Technology (THz); RF Hardware Modeling}},
  howpublished = {ETSI GR THz 004 V1.1.1},
  month        = jan,
  year         = {2025}
}

@ARTICLE{liu2022isac_jsac,
  author  = {Liu, Fan and others},
  journal = {IEEE J. Sel. Areas Commun.},
  title   = {{Integrated Sensing and Communications: Toward Dual-Functional Wireless Networks for 6G and Beyond}},
  year    = {2022},
  volume  = {40},
  number  = {6},
  pages   = {1728-1767},
  doi     = {10.1109/JSAC.2022.3156632}
}

@ARTICLE{han2024thzisac,
  author  = {Han, Chong and Wu, Yongzhi and Chen, Zhi and Chen, Yi and Wang, Guangjian},
  journal = {IEEE Commun. Mag.},
  title   = {{THz ISAC: A Physical-Layer Perspective of Terahertz Integrated Sensing and Communication}},
  year    = {2024},
  volume  = {62},
  number  = {2},
  pages   = {102-108},
  doi     = {10.1109/MCOM.001.2200404}
}

@INPROCEEDINGS{sarajlic2023subthz,
  author    = {Sarajli\'c, Muris and others},
  booktitle = {Proc. Joint Eur. Conf. Netw. Commun. 6G Summit (EuCNC/6G Summit)},
  title     = {{Waveforms for sub-THz 6G: Design Guidelines}},
  year      = {2023},
  pages     = {168-173},
  doi       = {10.1109/EuCNC/6GSummit58263.2023.10188254}
}

@ARTICLE{zhang2025uavthzisac,
  author  = {Zhang, Ruoyu and Wu, Wen and Chen, Xiaoming and Gao, Zhen and Cai, Yueming},
  journal = {IEEE Veh. Technol. Mag.},
  title   = {{Terahertz Integrated Sensing and Communication-Empowered UAVs in 6G: A Transceiver Design Perspective}},
  year    = {2026},
  volume  = {21},
  number  = {1},
  pages   = {71-80},
  doi     = {10.1109/MVT.2025.3531088}
}

@ARTICLE{abbasi2023d2d,
  author  = {Abbasi, Naveed A. and others},
  journal = {IEEE Trans. Wireless Commun.},
  title   = {{THz Band Channel Measurements and Statistical Modeling for Urban D2D Environments}},
  year    = {2023},
  volume  = {22},
  number  = {3},
  pages   = {1466-1479},
  doi     = {10.1109/TWC.2022.3184929}
}

@article{li2025dtecm,
  author  = {Li, Yuanbo and Yu, Ziming and Han, Chong},
  title   = {{DTECM: Digital Twin Enabled Channel Measurement and Modeling in Terahertz Urban Macrocell}},
  journal = {arXiv preprint arXiv:2504.17673},
  year    = {2025}
}

@misc{almuallim_gbsm,
  author       = {AlMuallim, Abdullah F. and Sani, Samuel S. and Gerstacker, Wolfgang and Gurbuz, Ozgur},
  title        = {{Environment Aware Geometry Based Stochastic Channel Modeling for THz Band UAV Communications}},
  howpublished = {Presented at the IEEE 27th Int. Workshop Signal Process. Artif. Intell. Wireless Commun. (SPAWC), Athens, Greece},
  month        = sep,
  year         = {2026}
}

@book{beckmann1963,
  author    = {Beckmann, Petr and Spizzichino, Andr{\'e}},
  title     = {The Scattering of Electromagnetic Waves From Rough Surfaces},
  publisher = {Pergamon},
  address   = {Oxford, U.K.},
  year      = {1963}
}

@ARTICLE{myung2006scfdma,
  author  = {Myung, Hyung G. and Lim, Junsung and Goodman, David J.},
  journal = {IEEE Veh. Technol. Mag.},
  title   = {{Single Carrier FDMA for Uplink Wireless Transmission}},
  year    = {2006},
  volume  = {1},
  number  = {3},
  pages   = {30-38}
}

@ARTICLE{falconer2002,
  author  = {Falconer, D. and Ariyavisitakul, S. L. and Benyamin-Seeyar, A. and Eidson, B.},
  journal = {IEEE Commun. Mag.},
  title   = {{Frequency domain equalization for single-carrier broadband wireless systems}},
  year    = {2002},
  volume  = {40},
  number  = {4},
  pages   = {58-66},
  doi     = {10.1109/35.995852}
}

@INPROCEEDINGS{hadani2017otfs,
  author    = {Hadani, R. and others},
  booktitle = {Proc. IEEE Wireless Commun. Netw. Conf. (WCNC)},
  title     = {{Orthogonal Time Frequency Space Modulation}},
  year      = {2017},
  pages     = {1-6},
  doi       = {10.1109/WCNC.2017.7925924}
}

@ARTICLE{raviteja2019rcp,
  author  = {Raviteja, P. and Hong, Yi and Viterbo, Emanuele and Biglieri, Ezio},
  journal = {IEEE Trans. Veh. Technol.},
  title   = {{Practical Pulse-Shaping Waveforms for Reduced-Cyclic-Prefix OTFS}},
  year    = {2019},
  volume  = {68},
  number  = {1},
  pages   = {957-961}
}

@ARTICLE{lin2022oddm,
  author  = {Lin, Hai and Yuan, Jinhong},
  journal = {IEEE Trans. Wireless Commun.},
  title   = {{Orthogonal Delay-Doppler Division Multiplexing Modulation}},
  year    = {2022},
  volume  = {21},
  number  = {12},
  pages   = {11024-11037},
  doi     = {10.1109/TWC.2022.3188776}
}

@ARTICLE{bemani2023afdm,
  author  = {Bemani, Ali and Ksairi, Nassar and Kountouris, Marios},
  journal = {IEEE Trans. Wireless Commun.},
  title   = {{Affine Frequency Division Multiplexing for Next Generation Wireless Communications}},
  year    = {2023},
  volume  = {22},
  number  = {11},
  pages   = {8214-8229},
  doi     = {10.1109/TWC.2023.3260906}
}

@INPROCEEDINGS{thaj2022upsc,
  author    = {Thaj, Tharaj and Viterbo, Emanuele},
  booktitle = {Proc. IEEE Wireless Commun. Netw. Conf. (WCNC)},
  title     = {{Unitary-Precoded Single-Carrier Waveforms for High Mobility: Detection and Channel Estimation}},
  year      = {2022},
  pages     = {962-967},
  doi       = {10.1109/WCNC51071.2022.9772003}
}

@ARTICLE{rou2024spm,
  author  = {Rou, Hyeon Seok and others},
  journal = {IEEE Signal Process. Mag.},
  title   = {{From Orthogonal Time--Frequency Space to Affine Frequency-Division Multiplexing: A comparative study of next-generation waveforms for integrated sensing and communications in doubly dispersive channels}},
  year    = {2024},
  volume  = {41},
  number  = {5},
  pages   = {71-86},
  doi     = {10.1109/MSP.2024.3422653}
}

@INPROCEEDINGS{mcwade2026,
  author    = {McWade, Stephen and Farhang, Arman},
  booktitle = {Proc. IEEE Int. Conf. Commun. (ICC)},
  title     = {{Comparison of OTFS and OFDM for RIS-aided Systems in the Presence of Phase Noise}},
  year      = {2026},
  pages     = {1-6},
  doi       = {10.1109/ICC59461.2026.11587966}
}

@ARTICLE{tarboush2022,
  author  = {Tarboush, Simon and Sarieddeen, Hadi and Alouini, Mohamed-Slim and Al-Naffouri, Tareq Y.},
  journal = {IEEE Open J. Commun. Soc.},
  title   = {{Single- Versus Multicarrier Terahertz-Band Communications: A Comparative Study}},
  year    = {2022},
  volume  = {3},
  pages   = {1466-1486},
  doi     = {10.1109/OJCOMS.2022.3201038}
}

@ARTICLE{surabhi2019,
  author  = {Surabhi, G. D. and Augustine, Rose Mary and Chockalingam, A.},
  journal = {IEEE Trans. Wireless Commun.},
  title   = {{On the Diversity of Uncoded OTFS Modulation in Doubly-Dispersive Channels}},
  year    = {2019},
  volume  = {18},
  number  = {6},
  pages   = {3049-3063},
  doi     = {10.1109/TWC.2019.2909205}
}

@ARTICLE{tajer2010,
  author  = {Tajer, Ali and Nosratinia, Aria},
  journal = {IEEE Trans. Wireless Commun.},
  title   = {{Diversity order in ISI channels with single-carrier frequency-domain equalizers}},
  year    = {2010},
  volume  = {9},
  number  = {3},
  pages   = {1022-1032},
  doi     = {10.1109/TWC.2010.03.081020}
}

@ARTICLE{liu2003lcp,
  author  = {Liu, Zhiqiang and Xin, Yan and Giannakis, Georgios B.},
  journal = {IEEE Trans. Commun.},
  title   = {{Linear Constellation Precoding for OFDM With Maximum Multipath Diversity and Coding Gains}},
  year    = {2003},
  volume  = {51},
  number  = {3},
  pages   = {416-427},
  doi     = {10.1109/TCOMM.2003.809791}
}

@ARTICLE{caire1998bicm,
  author  = {Caire, G. and Taricco, G. and Biglieri, E.},
  journal = {IEEE Trans. Inf. Theory},
  title   = {{Bit-interleaved coded modulation}},
  year    = {1998},
  volume  = {44},
  number  = {3},
  pages   = {927-946},
  doi     = {10.1109/18.669123}
}

@ARTICLE{martinez2009bicm,
  author  = {Martinez, Alfonso and Guill{\'e}n i F{\`a}bregas, Albert and Caire, Giuseppe and Willems, Frans M. J.},
  journal = {IEEE Trans. Inf. Theory},
  title   = {{Bit-Interleaved Coded Modulation Revisited: A Mismatched Decoding Perspective}},
  year    = {2009},
  volume  = {55},
  number  = {6},
  pages   = {2756-2765}
}

@ARTICLE{liu2025ofdm_sidelobe,
  author  = {Liu, Fan and others},
  journal = {IEEE Trans. Inf. Theory},
  title   = {{CP-OFDM Achieves the Lowest Average Ranging Sidelobe Under QAM/PSK Constellations}},
  year    = {2025},
  volume  = {71},
  number  = {9},
  pages   = {6950-6967},
  doi     = {10.1109/TIT.2025.3591267}
}

@ARTICLE{du2026wiener,
  author  = {Du, Z. and others},
  journal = {IEEE Trans. Wireless Commun.},
  title   = {{Probabilistic Constellation Shaping for OFDM ISAC Signals Under Temporal-Frequency Filtering}},
  year    = {2026},
  volume  = {25},
  pages   = {12914-12929},
  doi     = {10.1109/TWC.2026.3660948}
}

@INPROCEEDINGS{rou2026af,
  author    = {Rou, Hyeon Seok and de Abreu, Giuseppe Thadeu Freitas},
  booktitle = {Proc. IEEE Int. Conf. Commun. (ICC)},
  title     = {{Normalized Ambiguity Function Characteristics of OFDM, OTFS, AFDM, and CP-AFDM for ISAC}},
  year      = {2026},
  pages     = {1-6},
  doi       = {10.1109/ICC59461.2026.11588054}
}

@article{nr_isac_limits2026,
  author  = {Fern{\'a}ndez, Santiago and Gim{\'e}nez, Javier and Aguayo-Torres, Mari Carmen and Cort{\'e}s, Jos{\'e} A.},
  title   = {{Integrated sensing and communications in the 3GPP New Radio: sensing limits}},
  journal = {arXiv preprint arXiv:2603.28318},
  year    = {2026}
}

@ARTICLE{an2023pdrate,
  author  = {An, Jiancheng and Li, Hongbin and Ng, Derrick Wing Kwan and Yuen, Chau},
  journal = {IEEE Trans. Wireless Commun.},
  title   = {{Fundamental Detection Probability vs. Achievable Rate Tradeoff in Integrated Sensing and Communication Systems}},
  year    = {2023},
  volume  = {22},
  number  = {12},
  pages   = {9835-9853},
  doi     = {10.1109/TWC.2023.3273850}
}

@ARTICLE{finn1968cfar,
  author  = {Finn, H. M. and Johnson, R. S.},
  title   = {{Adaptive detection mode with threshold control as a function of spatially sampled clutter-level estimates}},
  journal = {RCA Review},
  volume  = {29},
  number  = {3},
  pages   = {414-464},
  month   = sep,
  year    = {1968}
}

@INPROCEEDINGS{rapp1991,
  author    = {Rapp, Christoph},
  title     = {{Effects of HPA-nonlinearity on a 4-DPSK/OFDM-signal for a digital sound broadcasting system}},
  booktitle = {Proc. 2nd Eur. Conf. Satellite Commun. (ESA SP-332)},
  address   = {Li{\`e}ge, Belgium},
  month     = oct,
  year      = {1991},
  pages     = {179-184}
}

@ARTICLE{dardari2000td,
  author  = {Dardari, D. and Tralli, V. and Vaccari, A.},
  journal = {IEEE Trans. Commun.},
  title   = {{A theoretical characterization of nonlinear distortion effects in OFDM systems}},
  year    = {2000},
  volume  = {48},
  number  = {10},
  pages   = {1755-1764},
  doi     = {10.1109/26.871400}
}

@ARTICLE{petrovic2007pn,
  author  = {Petrovic, Denis and Rave, Wolfgang and Fettweis, Gerhard},
  journal = {IEEE Trans. Commun.},
  title   = {{Effects of Phase Noise on OFDM Systems With and Without PLL: Characterization and Compensation}},
  year    = {2007},
  volume  = {55},
  number  = {8},
  pages   = {1607-1616},
  doi     = {10.1109/TCOMM.2007.902593}
}

@ARTICLE{keskin2023pn,
  author  = {Keskin, Musa Furkan and Wymeersch, Henk and Koivunen, Visa},
  journal = {IEEE Trans. Signal Process.},
  title   = {{Monostatic Sensing With OFDM Under Phase Noise: From Mitigation to Exploitation}},
  year    = {2023},
  volume  = {71},
  pages   = {1363-1378},
  doi     = {10.1109/TSP.2023.3266976}
}

@Article{Sekeroglu_2025,
AUTHOR = {Sekeroglu, Berkay and Erdem, Mikail and Gurbuz, Ozgur and Saeed, Akhtar and Sendag, Hayrettin Cagan and Kulaksizoglu, Murat},
TITLE = {{Absorption Loss Modeling Tools for Terahertz Band Drone Communications}},
JOURNAL = {Sensors},
VOLUME = {25},
YEAR = {2025},
NUMBER = {16},
ARTICLE-NUMBER = {4957}
}

\end{document}